\documentclass[10pt]{article}
\usepackage{amsmath}
\usepackage{amsfonts}
\usepackage{amsmath,amssymb}
\usepackage{amssymb, amscd, amsthm}
\usepackage{graphicx}
\usepackage{color}
\usepackage{xcolor}
\usepackage{url}
\usepackage{diagbox}
\usepackage{longtable}
\usepackage{booktabs}
\usepackage{multirow}
\usepackage{booktabs,array,tabularx}
\usepackage{cite}
\usepackage{float}
\usepackage{tikz}
\renewcommand{\arraystretch}{1.3}

\newtheorem{theorem}{Theorem}

\newtheorem{lemma}{Lemma}
\newtheorem{definition}{Definition}
\newtheorem{corollary}{Corollary}
\newcommand{\Tr}{{{\rm Tr}}}

\newcommand{\F}{\mathbb{F}}

\begin{document}
\title{All Nonbinary Niho-Type Sequences with Four-Valued Cross Correlation}
\author{Yuehui Cui, Jinquan Luo \thanks{Yuehui Cui and Jinquan Luo are with School of Mathematics and Statistics \& Hubei Key Laboratory of Mathematical Sciences, Central China Normal University, Wuhan China 430079. \newline
E-mails: hfcyh1@163.com(Y.Cui),  luojinquan@ccnu.edu.cn(J.Luo)}}

\maketitle
\begin{abstract}
In this paper, we determine all Niho-type decimations \(d\) for which the set of cross correlation values between a \(p\)-ary \(m\)-sequence of period \(p^{2m}-1\) and all its \(d\)-decimated sequences has exactly four elements, where \(p\) is an odd prime and \(m\ge1\). Up to multiplication by \(p^m\) modulo \(p^{2m}-1\), the representatives satisfying \(d\equiv1\pmod{p^m-1}\) are \(2p^m-1\), its multiplicative inverse when \(3\nmid(p^m+1)\), and \(\bigl((p^m+1)/2\bigr)^2\) when \(p^m\equiv1\pmod4\). For odd prime \(p\), this classification answers a question of Ranto and Rosendahl (IEEE Trans. Inf. Theory 52(12):5533--5536, 2006) by identifying all Niho-type decimations that yield four-valued cross correlation between two \(m\)-sequences.
\end{abstract}

\noindent\textbf{Keywords:} \(m\)-sequence, Niho-type decimation, cross correlation, exponential sum.

\par\smallskip
\noindent\textbf{Mathematics Subject Classification (2020).}\quad 94A55, 11T23, 11T06.

\section{Introduction}
Sequences with low cross correlation are important in radar systems and code-division multiple access (CDMA) communications. For background on sequence design and its applications, see~\cite{GG,HL}. Let \(\boldsymbol{\xi}=(\xi(n))_{n=0}^{L-1}\) and \(\boldsymbol{\eta}=(\eta(n))_{n=0}^{L-1}\) be two \(p\)-ary sequences of length \(L\), where \(p\) is a prime. The cross correlation function of \(\boldsymbol{\xi}\) and \(\boldsymbol{\eta}\) at shift \(\tau\) is defined by 
\begin{equation}\label{dfCss}
C_{\boldsymbol{\xi},\boldsymbol{\eta}}(\tau)=\sum_{n=0}^{L-1}\zeta_p^{\,\xi(n+\tau)-\eta(n)},\qquad 0\le\tau<L,
\end{equation}
where \(\zeta_p=\exp(2\pi\sqrt{-1}/p)\) is a primitive complex \(p\)-th root of unity and the sequence indices are taken modulo \(L\). The cross correlation distribution specifies the values of \(C_{\boldsymbol{\xi},\boldsymbol{\eta}}(\tau)\) and their frequencies as \(\tau\) ranges from \(0\) to \(L-1\).

A basic problem in sequence design is to find positive integers \(d\) for which the cross correlation between \(\boldsymbol{\xi}\) and its \(d\)-decimated sequence \(\eta(n)=\xi(dn)\) takes only a few values, and to determine their frequencies. More generally, put \(g=\gcd(d,L)\) and consider the sequences~\cite{HKN,Luo,LuoB,NH1,NH2,Yao}
\[
\boldsymbol{\eta}_\ell=(\eta_\ell(n))_{n=0}^{L-1},\qquad \eta_\ell(n)=\xi(dn+\ell),\qquad 0\le\ell<g .
\]
If \(\ell'\equiv\ell\pmod g\), the congruence \(dj_0\equiv\ell'-\ell\pmod L\) has a solution and \(\eta_{\ell'}(n)=\eta_\ell(n+j_0)\). Hence it suffices to consider \(0\le\ell<g\). 

Let \(q=p^m\), where \(m\) is a positive integer. We consider a \(p\)-ary maximal-length linear sequence, or \(m\)-sequence, of length \(L=q^2-1\). Let \(\F_{q^2}\) be the finite field with \(q^2\) elements and let \(\psi\) be a primitive element of its multiplicative group \(\F_{q^2}^*=\F_{q^2}\setminus\{0\}\). For \(i\mid j\), write \(\Tr_i^j(x)=\sum_{h=0}^{j/i-1}x^{p^{ih}}\) for the trace from \(\F_{p^j}\) to \(\F_{p^i}\). We take \(\xi(n)=\Tr_1^{2m}(\psi^n)\) and \(\eta_\ell(n)=\Tr_1^{2m}(\psi^{dn+\ell})\). We denote the cross correlation function of \(\boldsymbol{\xi}\) and \(\boldsymbol{\eta}_\ell\) by \(C_\ell(\tau)\). By~\eqref{dfCss},
\begin{equation}\label{eq:corr}
C_\ell(\tau)=\sum_{n=0}^{q^2-2}
\zeta_p^{\,\Tr_1^{2m}(\psi^{n+\tau}-\psi^{dn+\ell})},
\qquad 0\le\ell<g,\quad 0\le\tau<q^2-1 .
\end{equation}
We will study the possible values of \(C_\ell(\tau)\) and their frequencies as \(\tau\) ranges from \(0\) to \(q^2-2\) for each fixed \(\ell\). The set of all distinct cross correlation values as both \(\ell\) and \(\tau\) vary is given by
\begin{equation}\label{eq:union}
\bigcup_{\ell=0}^{g-1}\{C_\ell(\tau):0\le\tau<q^2-1\}.
\end{equation}

Niho-type decimations provide a useful algebraic setting for investigating this problem. A normalized Niho exponent \(d\) over \(\F_{p^{2m}}\) satisfies \(d\equiv1\pmod{p^m-1}\). Throughout the rest of the paper, \(p\) is odd. We write
\begin{equation}\label{eq:d}
d=1+s(q-1),\qquad 0\le s\le q .
\end{equation}

Niho exponents were introduced in the study of the cross correlation of binary \(m\)-sequences~\cite{Niho}. In sequence design, the cross correlation of \(m\)-sequences with their Niho-type decimations has been studied extensively. For example, Dobbertin, Felke, Helleseth and Rosendahl~\cite{DFHR} used Dickson polynomials to study Niho-type cross correlation functions and related them to Kloosterman sums. For the decimation \(d=3(q-1)+1\), Xia et al.~\cite{Xia,xia2} studied the binary and ternary cases, respectively, and Xiong and Yan~\cite{xiong} treated the case \(p\ge5\) under the assumption \(\gcd(d,q^2-1)=1\).  Xiong and Yan~\cite{Xiong.Yan.niho4} also determined the cross correlation distribution for the binary Niho-type decimation \(d=4(2^m-1)+1\), showing that the cross correlation takes either five or six distinct values.

Niho exponents have also been used to construct locally-APN power functions, bent functions, linear codes and permutation polynomials over finite fields. For example, Xie et al.~\cite{Xie.Mesnager.Li.He.Zeng} constructed a family of locally-APN Niho-type power functions in characteristic two. Li, Feng and Ge~\cite{LFG} determined the weight distributions of three classes of cyclic codes with Niho exponents. For further results on cyclic codes with generalized Niho exponents, see~\cite{LiXiongYan2026,XiongEtAl2016}. For a survey of applications of Niho exponents to bent functions, cyclic codes and permutation polynomials, see Li and Zeng~\cite[Sections~3--5]{LZ}.

We next recall some known results on four-valued cross correlation arising from Niho-type decimations in odd characteristic. For \(d=2q-1\), we have \(g=\gcd(3,q+1)\). When \(3\nmid(q+1)\), Helleseth~\cite{Hel} determined the four-valued cross correlation distribution between two \(m\)-sequences of period \(q^2-1\). When \(3\mid(q+1)\), Xia, He and Chen~\cite{XHC} determined the four-valued cross correlation distribution for each of the three decimated sequences of period \((q^2-1)/3\). For \(d=((q+1)/2)^2\) with \(q\equiv1\pmod4\), we have \(g=(q+1)/2\), and each decimated sequence has period \(2(q-1)\). Seo et al.~\cite{Seo} determined the four-valued cross correlation distributions for even \(m\). Luo~\cite{Luo} treated the general case \(q\equiv1\pmod4\).

When \(g=\gcd(d,q^2-1)=1\) and \(s\notin\{0,1\}\), Helleseth, Lahtonen and Rosendahl~\cite[Theorem~9]{HLR} proved that \(C_0(\tau)\) takes at least four distinct values. Ranto and Rosendahl~\cite{RR} distinguished two questions. Which Niho-type decimations give exactly four values? Which four values can occur? They answered the second question in~\cite[Theorem~12]{RR}. For \(g=1\) and odd \(p\), if the cross correlation is four-valued, then its values are \(-1-q\), \(-1\), \(-1+q\), and \(-1+2q\). In this case, \(\max_{0\le\tau<L}|C_0(\tau)|=2q-1\). The first question is also related to the problem of finding new four-valued cross correlation functions for a given prime \(p\), posed by Li and Zeng~\cite[Open Problem~2.1]{LZ}.

In this paper, we answer the first question of Ranto and Rosendahl for odd \(p\) and extend the classification to the case \(g>1\). The following theorem gives the complete list of decimations of the form~\eqref{eq:d} for which the set in~\eqref{eq:union} has exactly four elements. Moreover, we show that all four values occur for each fixed \(\ell\).

\begin{theorem}\label{th:main}
Let \(q=p^m\), where \(p\) is an odd prime and \(m\ge1\), and let \(d=1+s(q-1)\) with \(0\le s\le q\). Put \(g=\gcd(d,q^2-1)\). The set in~\eqref{eq:union} has exactly four elements if and only if, up to multiplication by \(q\) modulo \(q^2-1\), \(d\) is one of
\[
2q-1,\qquad
(2q-1)^{-1}\quad\bigl(3\nmid(q+1)\bigr),\qquad
\left(\frac{q+1}{2}\right)^2\quad(q\equiv1\pmod4),
\]
where the inverse is taken modulo \(q^2-1\). In each case, for every fixed \(\ell\) with \(0\le\ell<g\),
\[
\{C_\ell(\tau):0\le\tau<q^2-1\}=\{-1-q,-1,-1+q,-1+2q\}.
\]
\end{theorem}

The main part of the proof is to exclude all other exponents. In Section~\ref{sec:prelim} we express \(C_\ell(\tau)\) in terms of the number of roots of an equation on the unit circle. In Section~\ref{sec:proof} we first show that, for \(2\le s\le q\), exactly four values occur if and only if the equation has at most three roots for every choice of the two nonzero coefficients. We then use this bound to obtain a polynomial identity that restricts the possible values of \(s\). Section~\ref{conclusion} concludes the paper. 

\section{Preliminaries}\label{sec:prelim}
We collect the notation used below.

\medskip
\begingroup
\renewcommand{\arraystretch}{1.14}
\noindent\begin{tabularx}{\linewidth}{@{}c l >{\raggedright\arraybackslash}X@{}}
\textbullet & \(q,\ L\) & \(q=p^m\), with \(p\) an odd prime and \(m\ge1\), and \(L=q^2-1\).\\
\textbullet & \(\F_{q^2},\ \F_{q^2}^*\) & The field with \(q^2\) elements and its multiplicative group \(\F_{q^2}\setminus\{0\}\).\\
\textbullet & \(\psi,\ \alpha\) & A primitive element \(\psi\) of \(\F_{q^2}\) and the element \(\alpha=\psi^{q-1}\) of order \(q+1\).\\
\textbullet & \(\bar x\) & The conjugate \(x^q\) of \(x\in\F_{q^2}\) over \(\F_q\).\\
\textbullet & \(\Tr_{l_1}^{l_2}\) & The trace function from \(\F_{p^{l_2}}\) to \(\F_{p^{l_1}}\) for positive integers \(l_1,l_2\) satisfying \(l_1\mid l_2\). \\
\textbullet & \(U\) & The unit circle \(\{z\in\F_{q^2}^*:z^{q+1}=1\}=\langle\alpha\rangle\).\\
\textbullet & \(d,\ g\) & \(d=1+s(q-1)\), \(0\le s\le q\), and \(g=\gcd(d,q^2-1)\).\\
\textbullet & \(h_t\) & \(\displaystyle h_t=\frac{t-1}{t^r-1}\) for \(t\in U\setminus\{1,-1\}\), with \(r\) defined just before~\eqref{eq:normal}.\\[2pt]
\textbullet & \(\mathcal R\) & \(\mathcal R=\{t\in U\setminus\{1,-1\}:t^{r-1}\ne1\}\).\\
\end{tabularx}\par
\endgroup
\medskip

Since \(d\equiv1\pmod{q-1}\), we have \(\gcd(d,q-1)=1\). Together with \(d\equiv1-2s\pmod{q+1}\), this gives
\begin{equation}\label{eq:g}
g=\gcd(d,q^2-1)=\gcd(d,q+1)=\gcd(2s-1,q+1).
\end{equation}
In particular, \(g\) is odd. Since \(q+1\) is even, the quotient \((q+1)/g\) is even and hence at least two. Thus \(g\le(q+1)/2\).

Two decimations \(d\) and \(e\) are called equivalent if \(e\equiv p^j d\pmod L\), or if \(g=1\) and \(e\equiv p^j d^{-1}\pmod L\), for some \(0\le j<2m\). We use positive representatives for exponents. Equivalent decimations give the same set of cross correlation values in~\eqref{eq:union}. Multiplication of \(d\) by \(p^j\) modulo \(L\) permutes the individual cross correlation distributions according to \(\ell\mapsto p^j\ell\bmod g\). In particular,
\begin{equation}\label{eq:conj}
q\bigl(1+s(q-1)\bigr)\equiv1+(1-s)(q-1)\pmod{q^2-1}.
\end{equation}
Thus we may interchange \(s\) and \(1-s\) modulo \(q+1\). Since \(q+1\) is even, precisely one of these two residues is even.

Rosendahl~\cite{Ros} generalized Niho's theorem to nonbinary \(m\)-sequences and considered \(C_0(\tau)\) in our notation. The exponential sum formula of Li, Feng and Ge~\cite[Lemma~2]{LFG} gives the following result for every \(0\le\ell<g\).
\begin{lemma}\label{lem:circle}
For \(u\in\F_{q^2}^*\) and \(v\in\F_{q^2}\), let \(k(u,v)\) be the number of distinct solutions of
\begin{equation}\label{eq:roots}
uz^s+\bar u z^{1-s}=v+\bar v z,\qquad z\in U.
\end{equation}
For \(0\le\ell<g\) and \(0\le\tau<L\), we have
\begin{equation}\label{eq:red}
C_\ell(\tau)=q\bigl(k(\psi^\ell,\psi^\tau)-1\bigr)-1.
\end{equation}
Moreover,
\begin{equation}\label{eq:range}
\bigcup_{\ell=0}^{g-1}\{C_\ell(\tau):0\le\tau<L\}=\{q(k(u,v)-1)-1:u,v\in\F_{q^2}^*\}.
\end{equation}
\end{lemma}

\begin{proof}
Fix \(0\le\ell<g\) and \(0\le\tau<L\). For any integer \(j_0\), put \(u=\psi^{dj_0+\ell}\) and \(v=\psi^{j_0+\tau}\). With \(x=\psi^{n-j_0}\), we have \(vx=\psi^{n+\tau}\) and \(ux^d=\psi^{dn+\ell}\). As \(n\) runs from \(0\) to \(L-1\), \(x\) runs through \(\F_{q^2}^*\). Adding the term corresponding to \(x=0\) in~\eqref{eq:corr} gives
\[
C_\ell(\tau)+1=\sum_{x\in\F_{q^2}}\zeta_p^{\,\Tr_1^{2m}(vx-ux^d)}.
\]
In the notation of the exponential sum formula of Li, Feng and Ge~\cite[Lemma~2]{LFG}, take \(s_1=0\), \(s_2=s\), \(a=v\), \(b=-u\) and \(\lambda=1\). Replacing their unit circle variable by \(z^{-1}\) and multiplying the resulting equation by \(z^s\) gives~\eqref{eq:roots}. Since inversion permutes \(U\) and \(z^s\ne0\) on \(U\), the number of solutions is \(k(u,v)\). It follows that \(C_\ell(\tau)=q(k(u,v)-1)-1\). Taking \(j_0=0\) gives~\eqref{eq:red} and shows that the left-hand side of~\eqref{eq:range} is contained in the right-hand side.

Conversely, let \(u,v\in\F_{q^2}^*\). Write \(u=\psi^i\) and choose \(0\le\ell<g\) such that \(\ell\equiv i\pmod g\). Since \(g=\gcd(d,L)\), the congruence \(dj_0\equiv i-\ell\pmod L\) has an integer solution \(j_0\). Choose \(0\le\tau<L\) such that \(\psi^\tau=v\psi^{-j_0}\). Then \(u=\psi^{dj_0+\ell}\) and \(v=\psi^{j_0+\tau}\), so the calculation above gives \(q(k(u,v)-1)-1=C_\ell(\tau)\). This proves~\eqref{eq:range}.
\end{proof}

In particular, the root counts \(0,1,2,3\) correspond to \(-1-q,-1,-1+q,-1+2q\), respectively. We will sometimes need to consider \(v=0\) when solving equations, but \(v=0\) is excluded from~\eqref{eq:range}.

For \(u\in\F_{q^2}^*\), setting \(v=0\) in~\eqref{eq:roots} and dividing by \(uz^{1-s}\) gives \(z^{2s-1}=-\bar u/u\). Since \(U\) is cyclic, the kernel of \(z\mapsto z^{2s-1}\) has size \(\gcd(2s-1,q+1)=g\) by~\eqref{eq:g}. If one solution exists, multiplying it by the elements of the kernel gives all \(g\) solutions. Hence
\begin{equation}\label{eq:zero}
k(u,0)\in\{0,g\}.
\end{equation}

For fixed \(u\ne0\), we want to find nonzero \(v\) for which~\eqref{eq:roots} has a prescribed number of roots. We therefore fix \(z\in U\) and consider all \(v\) for which \(z\) is a root.

\begin{definition}\label{def:lines}
Regard \(\F_{q^2}\) as a two-dimensional vector space over \(\F_q\). An affine line in this plane is a set
\[
\mathcal L=v_0+\kappa\F_q=\{v_0+c\kappa:c\in\F_q\},\qquad v_0\in\F_{q^2},\quad \kappa\in\F_{q^2}^*.
\]
We say that \(\mathcal L\) passes through \(v\) if \(v\in\mathcal L\). For fixed \(u\in\F_{q^2}^*\) and each \(z\in U\), put
\[
\mathcal L_{u,z}=\{v\in\F_{q^2}:v+\bar v z=uz^s+\bar u z^{1-s}\}.
\]
\end{definition}

The next lemma turns the problem of counting roots into that of counting lines through a point. We will use the intersections of these lines to find \(v\) for which the equation has exactly one or two roots.

\begin{lemma}\label{lem:lines}
Fix \(u\in\F_{q^2}^*\). Each of the \(q+1\) sets \(\mathcal L_{u,z}\), \(z\in U\), defined in Definition~\ref{def:lines} is an affine line containing \(q\) points. For any two distinct elements \(z_1,z_2\in U\), the lines \(\mathcal L_{u,z_1}\) and \(\mathcal L_{u,z_2}\) meet in exactly one point. For every \(v\in\F_{q^2}\), exactly \(k(u,v)\) of these \(q+1\) lines pass through \(v\).
\end{lemma}

\begin{proof}
Since \(U=\langle\psi^{q-1}\rangle\), for each \(z\in U\) we can choose \(x\in\F_{q^2}^*\) with \(x^{q-1}=z\). Then \(\bar x=xz\), \(x^d=xz^s\) and \(\overline{x^d}=xz^{1-s}\), since \(\bar z=z^{-1}\). Multiplying~\eqref{eq:roots} by \(x\) therefore gives
\begin{equation}\label{eq:line}
v\in\mathcal L_{u,z}\quad\Longleftrightarrow\quad\Tr_m^{2m}(vx)=\Tr_m^{2m}(ux^d).
\end{equation}
The \(\F_q\)-linear map \(v\mapsto\Tr_m^{2m}(vx)\) takes the value \(2\ne0\) at \(v=x^{-1}\), so its kernel has dimension one by the rank--nullity theorem. Since \(v_0=ux^{d-1}\) satisfies~\eqref{eq:line}, \(\mathcal L_{u,z}\) is the translate of this kernel by \(v_0\) and has \(q\) points.

Let \(z_1,z_2\in U\) be distinct and choose \(x,y\in\F_{q^2}^*\) such that \(x^{q-1}=z_1\) and \(y^{q-1}=z_2\). By~\eqref{eq:line}, a point \(v\) lies on both \(\mathcal L_{u,z_1}\) and \(\mathcal L_{u,z_2}\) if and only if
\[
\begin{cases}
xv+\bar x\bar v=\Tr_m^{2m}(ux^d),\\
yv+\bar y\bar v=\Tr_m^{2m}(uy^d).
\end{cases}
\]
Since \(x\bar y-y\bar x=xy(z_2-z_1)\ne0\), eliminating \(\bar v\) gives
\[
v=\frac{\bar y\Tr_m^{2m}(ux^d)-\bar x\Tr_m^{2m}(uy^d)}{xy(z_2-z_1)}.
\]
It is straightforward to verify that this value of \(v\) satisfies both equations. Thus \(\mathcal L_{u,z_1}\) and \(\mathcal L_{u,z_2}\) meet in exactly one point.

By Definition~\ref{def:lines}, \(v\in\mathcal L_{u,z}\) precisely when \(z\) is a root of~\eqref{eq:roots}. Consequently,
\[
\#\{z\in U:v\in\mathcal L_{u,z}\}=\#\{z\in U:uz^s+\bar u z^{1-s}=v+\bar v z\}=k(u,v).
\]
Thus exactly \(k(u,v)\) of the \(q+1\) lines \(\mathcal L_{u,z}\), \(z\in U\), pass through \(v\).
\end{proof}

\section{Proof of Theorem~\ref{th:main}}\label{sec:proof}
By~\eqref{eq:range}, each distinct value of \(k(u,v)\) gives a distinct cross correlation value. We therefore ask when \(k(u,v)\) takes exactly four values as \(u\) and \(v\) range independently over \(\F_{q^2}^*\). For \(2\le s\le q\), we shall show that \(0,1,2\) always occur and that, if there is only one further value, it must be \(3\). When \(g=\gcd(d,q^2-1)=1\) and \(s\notin\{0,1\}\), the lower bound of four values and the restrictions on a four-valued cross correlation follow from \cite[Theorem~9]{HLR} and \cite[Lemma~9 and Theorem~12]{RR}. The following lemma treats both \(g=1\) and \(g>1\).

\begin{lemma}\label{lem:counts}
Let \(u\) and \(v\) range independently over \(\F_{q^2}^*\). If \(s=0\) or \(s=1\), the possible values of \(k(u,v)\) are \(1\) and \(q+1\). If \(2\le s\le q\), then \(k(u,v)\) takes each of the values \(0,1,2\) and at least one value greater than \(2\). For \(2\le s\le q\), the set in~\eqref{eq:union} has exactly four elements if and only if
\begin{equation}\label{eq:force}
k(u,v)\le3\qquad\text{for all }u,v\in\F_{q^2}^*.
\end{equation}
In this case, \(k(u,v)\) takes exactly the values \(0,1,2,3\), and
\begin{equation}\label{eq:twogcd}
\{\gcd(s,q+1),\gcd(1-s,q+1)\}=\{1,2\}.
\end{equation}
\end{lemma}
\begin{proof}
For \(s=0\), equation~\eqref{eq:roots} reduces to \((u-v)+(\bar u-\bar v)z=0\). If \(v=u\), every element of \(U\) is a root. If \(v\ne u\), the unique root is \(z=-(u-v)/(\bar u-\bar v)\), which belongs to \(U\) since \(z^q=z^{-1}\).

For \(s=1\), equation~\eqref{eq:roots} reduces to \((\bar u-v)+(u-\bar v)z=0\). If \(v=\bar u\), every element of \(U\) is a root. If \(v\ne\bar u\), the unique root is \(z=-(\bar u-v)/(u-\bar v)\), which again belongs to \(U\) since \(z^q=z^{-1}\). In either case, for each fixed \(u\ne0\), we can choose \(v\ne0\) so that the equation has either one root or \(q+1\) roots. Thus both \(1\) and \(q+1\) occur.

Suppose henceforth that \(2\le s\le q\). In Cases~1--4 we show that, as \(u\) and \(v\) range over \(\F_{q^2}^*\), the number of distinct roots of~\eqref{eq:roots} in \(U\) takes each of the values \(0,1,2\) and at least one value greater than \(2\).

\textbf{Case 1. Equation~\eqref{eq:roots} has no roots in \(U\).}
Fix \(u\in\F_{q^2}^*\). By Lemma~\ref{lem:lines}, each \(z\in U\) determines a line \(\mathcal L_{u,z}\) consisting of all \(v\in\F_{q^2}\) for which \(z\) is a root of~\eqref{eq:roots}. To obtain \(k(u,v)=0\), we need a nonzero \(v\) lying on none of these \(q+1\) lines.

We first show that no point \(v_0\in\F_{q^2}\) lies on all \(q+1\) lines. If such a point existed, then for this same pair \(u,v_0\), every \(z\in U\) would satisfy~\eqref{eq:roots}. Since \(z^{q+1}=1\), we have \(z^{1-s}=z^{q+2-s}\) on \(U\). Thus all \(q+1\) elements of \(U\) would be roots of \(uZ^s+\bar u Z^{q+2-s}-v_0-\overline{v_0}Z\). Both \(s\) and \(q+2-s\) lie between \(2\) and \(q\), and they are distinct since \(q+2\) is odd. As \(u\ne0\), this is a nonzero polynomial of degree at most \(q\), a contradiction.

Choose any two lines and let \(v_0\) be their unique point of intersection. By the preceding argument, at least one of the remaining lines does not pass through \(v_0\). Choose such a line as the third line. The three lines have \(q\) points each and three distinct pairwise intersections, so their union contains \(3q-3\) points. Each of the remaining \(q-2\) lines meets all three of these lines. At least two of its intersection points are distinct, since otherwise the first three lines would have a common point. Each remaining line therefore adds at most \(q-2\) points to the union. In total the lines cover at most \(3q-3+(q-2)^2=q^2-q+1\) of the \(q^2\) points of \(\F_{q^2}\). At least \(q-1\ge2\) points lie on none of the lines. At most one of them is zero, so \(k(u,v)=0\) for some \(v\ne0\).

\textbf{Case 2. Equation~\eqref{eq:roots} has exactly two distinct roots in \(U\).}
We first require \(1\) and \(\alpha=\psi^{q-1}\) to be roots and then choose \(u\) to exclude every other element of \(U\). Taking \(x=1\) and \(x=\psi\) in~\eqref{eq:line}, respectively, gives
\begin{equation}\label{eq:two}
\Tr_m^{2m}(v)=\Tr_m^{2m}(u),\qquad\Tr_m^{2m}(v\psi)=\Tr_m^{2m}(u\psi^d).
\end{equation}
For each fixed \(u\ne0\), these equations describe the two lines \(\mathcal L_{u,1}\) and \(\mathcal L_{u,\alpha}\) of Lemma~\ref{lem:lines} corresponding to \(z=1\) and \(z=\alpha\), respectively. Since \(\alpha\) has order \(q+1\), the two elements of \(U\) are distinct. Their lines therefore meet in exactly one point \(v\).

Expanding the two traces on the left of~\eqref{eq:two} gives \(v+\bar v=\Tr_m^{2m}(u)\) and \(\psi v+\bar\psi\bar v=\Tr_m^{2m}(u\psi^d)\). Subtracting \(\bar\psi\) times the first equation from the second eliminates \(\bar v\). We obtain \((\psi-\bar\psi)v=\Tr_m^{2m}(u\psi^d)-\bar\psi\Tr_m^{2m}(u)\). Since \(\psi\notin\F_q\), we have \(\psi-\bar\psi\ne0\), and hence
\begin{equation}\label{eq:explicit-v}
v=\frac{\Tr_m^{2m}(u\psi^d)-\bar\psi\Tr_m^{2m}(u)}{\psi-\bar\psi}.
\end{equation}
Moreover, \(\psi^d\notin\F_q\), since its order is \((q^2-1)/g\ge 2(q-1)>q-1\) by~\eqref{eq:g} and the fact that \(g\) is odd. If \(v=0\), both traces on the right of~\eqref{eq:two} would vanish, giving \(u+\bar u=0\) and \(\psi^d u+\overline{\psi^d}\bar u=0\). Subtracting \(\overline{\psi^d}\) times the first equation from the second gives \((\psi^d-\overline{\psi^d})u=0\). Since \(\psi^d\notin\F_q\), this forces \(u=0\), a contradiction. Hence \(v\ne0\).

We next describe all possible third roots. Since \(1,\psi\) form a basis of \(\F_{q^2}\) over \(\F_q\), no two of the \(q+1\) elements \(1,\psi\) and \(1+c\psi\) (\(c\in\F_q^*\)) differ by a factor in \(\F_q^*\). Their \((q-1)\)-st powers are therefore distinct and exhaust \(U\). Thus every element of \(U\setminus\{1,\alpha\}\) can be written uniquely as \((1+c\psi)^{q-1}\) with \(c\in\F_q^*\).

For \(x=1+c\psi\), using~\eqref{eq:two} gives
\begin{align*}
\Tr_m^{2m}(vx)=\Tr_m^{2m}(v)+c\Tr_m^{2m}(v\psi)=\Tr_m^{2m}(u)+c\Tr_m^{2m}(u\psi^d)=\Tr_m^{2m}\bigl(u(1+c\psi^d)\bigr).
\end{align*}
Comparing with~\eqref{eq:line}, we see that \(x^{q-1}\) is a third root if and only if
\begin{equation}\label{eq:third}
\Tr_m^{2m}\bigl(u(x^d-1-c\psi^d)\bigr)=0.
\end{equation}
We must show that \(x^d-1-c\psi^d\ne0\), since otherwise this third root would occur for every \(u\).

Suppose, to the contrary, that \(x^d=1+c\psi^d\). Since \(x^{q+1}\in\F_q\) and \(d\equiv1\pmod{q-1}\), raising both sides to the power \(q+1\) and using \(x=1+c\psi\) gives
\[
(1+c\psi^d)^{q+1}=(x^d)^{q+1}=(x^{q+1})^d=x^{q+1}=(1+c\psi)^{q+1}.
\]
Since \(c\in\F_q^*\), we have \(c^q=c\). Expanding both sides, we obtain
\[
1+c(\psi^d+\overline{\psi^d})+c^2(\psi^d)^{q+1}=1+c(\psi+\bar\psi)+c^2\psi^{q+1}.
\]
Since \(\psi^{q+1}\in\F_q\) and \(d\equiv1\pmod{q-1}\), we also have \((\psi^d)^{q+1}=(\psi^{q+1})^d=\psi^{q+1}\). Hence the terms in \(c^2\) cancel. Dividing by \(c\ne0\) gives \(\psi^d+\overline{\psi^d}=\psi+\bar\psi\). The pairs \(\psi^d,\overline{\psi^d}\) and \(\psi,\bar\psi\) thus have the same sum and product. Hence
\[
(X-\psi^d)(X-\overline{\psi^d})=X^2-(\psi+\bar\psi)X+\psi^{q+1}=(X-\psi)(X-\bar\psi).
\]
It follows that \(\psi^d=\psi\) or \(\psi^d=\psi^q\). Since \(\psi\) has order \(q^2-1\), we have \(d\equiv1\) or \(d\equiv q\pmod{q^2-1}\). Substituting \(d=1+s(q-1)\) and cancelling \(q-1\) gives \(s\equiv0\) or \(s\equiv1\pmod{q+1}\), contrary to \(2\le s\le q\). This proves that \(x^d-1-c\psi^d\ne0\).

For each fixed \(c\in\F_q^*\), consider the \(\F_q\)-linear map
\[
\F_{q^2}\longrightarrow\F_q,\qquad u\longmapsto\Tr_m^{2m}\bigl(u(x^d-1-c\psi^d)\bigr),\qquad x=1+c\psi.
\]
At \(u=(x^d-1-c\psi^d)^{-1}\) its value is \(\Tr_m^{2m}(1)=2\ne0\). Its image therefore has dimension one over \(\F_q\). The domain has dimension two, so the rank--nullity theorem gives \(2-1=1\) for the dimension of the kernel. Thus exactly \(q-1\) nonzero choices of \(u\) satisfy~\eqref{eq:third} for this \(c\).

There are \(q-1\) choices of \(c\). For each \(c\in\F_q^*\), the nonzero elements of the kernel of the above linear map are precisely the \(u\in\F_{q^2}^*\) for which \((1+c\psi)^{q-1}\) is a third root of~\eqref{eq:roots}, with \(v\) given by~\eqref{eq:explicit-v}. Each of the \(q-1\) kernels contains \(q-1\) nonzero elements. Thus their union contains at most \((q-1)^2\) nonzero elements of \(\F_{q^2}\), since the same \(u\) may belong to more than one kernel. Since \((q^2-1)-(q-1)^2=2(q-1)>0\), we can choose \(u\ne0\) outside this union. For this \(u\), take \(v\) as in~\eqref{eq:explicit-v}. As shown above, \(v\ne0\), and~\eqref{eq:two} ensures that \(1\) and \(\alpha\) are roots. Our choice of \(u\) excludes \eqref{eq:third} for every \(c\in\F_q^*\). Since every element of \(U\setminus\{1,\alpha\}\) has the form \((1+c\psi)^{q-1}\) for some \(c\in\F_q^*\), the only roots of~\eqref{eq:roots} are \(1\) and \(\alpha\). Thus \(k(u,v)=2\).

\textbf{Case 3. Equation~\eqref{eq:roots} has at least three distinct roots in \(U\).} For any \(\rho,\sigma\in U\), choose \(u\ne0\) such that \(\bar u/u=\rho/\sigma\) and put \(v=u\rho\). Such a choice is possible because \(u\mapsto u^{q-1}\) maps \(\F_{q^2}^*\) onto \(U\). Since \(\bar\rho=\rho^{-1}\), we have \(\bar v=\bar u/\rho=u/\sigma\). Expanding the product on the right gives
\begin{equation}\label{eq:factor}
uz^s+\bar u z^{1-s}-v-\bar v z=-\frac{u}{\sigma}(z^s-\rho)(z^{1-s}-\sigma).
\end{equation}
Counting the roots of the two factors separately counts a common root twice. If \(z\in U\) is a common root of the two factors in~\eqref{eq:factor}, then \(z^s=\rho\) and \(z^{1-s}=\sigma\). Multiplying these two equations gives \(z=z^s z^{1-s}=\rho\sigma\). Thus the two factors have at most one common root, and the only possible common root is \(\rho\sigma\). This element is a common root if and only if \((\rho\sigma)^s=\rho\), since in that case \((\rho\sigma)^{1-s}=(\rho\sigma)/\rho=\sigma\).

In this case and in the proof of the equivalence below, we may assume that \(s\) is even. Indeed, replacing \(s\) by \(1-s\) modulo \(q+1\) and \(u\) by \(\bar u\) interchanges the two terms on the left of~\eqref{eq:roots} without changing the equation. As \(u\) ranges over \(\F_{q^2}^*\), so does \(\bar u\). Since \(2\le s\le q\), the representative of \(1-s\) modulo \(q+1\) in \(\{0,\ldots,q\}\) is \(1-s+(q+1)=q+2-s\), which also lies in \(\{2,\ldots,q\}\). The two representatives \(s\) and \(q+2-s\) have opposite parity because their sum \(q+2\) is odd. Thus exactly one of them is even. With the even representative denoted by \(s\), put \(g_1=\gcd(s,q+1)\), \(g_2=\gcd(1-s,q+1)\). Since \(U\) is cyclic of order \(q+1\), the equations \(z^s=1\) and \(z^{1-s}=1\) have \(g_1\) and \(g_2\) roots in \(U\), respectively. Here \(g_1\) is even with \(2\le g_1<q+1\), and \(g_2\) is odd.

If \(g_2>1\), take \(\rho=\alpha\) and \(\sigma=1\). Writing \(z=\alpha^j\), we see that \(z^s=\alpha\) would imply \(js\equiv1\pmod{q+1}\), which is impossible since both \(s\) and \(q+1\) are even. Thus only the second factor in~\eqref{eq:factor} has roots, giving \(k(u,v)=g_2\ge3\). If instead \(\rho=\sigma=1\), the two factors have precisely one common root, namely \(1\). We then obtain \(k(u,v)=g_1+g_2-1>g_2\). In this case two distinct root counts exceed two.

If \(g_2=1\), the map \(z\mapsto z^{1-s}\) permutes \(U\). Take \(\rho=1\). For \(\sigma=1\), the only root of the second factor is \(1\), already a root of the first. This gives \(k(u,v)=g_1\). Since \(g_1<q+1\), we can also choose \(\varepsilon\in U\) with \(\varepsilon^s\ne1\) and set \(\sigma=\varepsilon^{1-s}\). Now the only root of the second factor is \(\varepsilon\), which is not a root of the first. This gives \(k(u,v)=g_1+1\ge3\).

\textbf{Case 4. Equation~\eqref{eq:roots} has exactly one root in \(U\).} Take \(u\ne0\) and \(v_0\ne0\) with \(k(u,v_0)\ge3\), as in Case~3. Keep this \(u\) fixed and vary \(v\). By Lemma~\ref{lem:lines}, exactly \(k(u,v_0)\) of the \(q+1\) lines \(\mathcal L_{u,t}\), \(t\in U\), pass through \(v_0\). Fix any one of the lines through \(v_0\), say \(\mathcal L_{u,z}\). Each of the other \(q\) lines \(\mathcal L_{u,t}\), \(t\in U\setminus\{z\}\), meets \(\mathcal L_{u,z}\) in exactly one point. At least two of these \(q\) lines meet \(\mathcal L_{u,z}\) at \(v_0\), so there are at most \(1+(q-2)=q-1\) distinct points of intersection on \(\mathcal L_{u,z}\). Thus, among the \(q\) points \(v\in\F_{q^2}\) on \(\mathcal L_{u,z}\), at least one lies on no other line in the family \(\{\mathcal L_{u,t}:t\in U\}\). Choose one such point on each of the \(k(u,v_0)\) lines through \(v_0\). The chosen points are distinct because each lies on exactly one line of the family. At most one of these points can be \(v=0\). Hence \(k(u,v)=1\) for some \(v\ne0\).

We now show that the set in~\eqref{eq:union} has exactly four elements if and only if~\eqref{eq:force} holds.

Suppose that the set in~\eqref{eq:union} has exactly four elements. By~\eqref{eq:range}, \(k(u,v)\) takes exactly four distinct values. Since \(0,1,2\) all occur, only one value can exceed two. Use the even representative of \(s\) and the notation of Case~3. If \(g_2>1\), the counts \(g_2\) and \(g_1+g_2-1\) are distinct and both exceed two. Thus \(g_2=1\). If \(g_1>2\), the counts \(g_1\) and \(g_1+1\) give the same contradiction. Hence \(g_1=2\) and the fourth value is \(g_1+1=3\). This proves~\eqref{eq:force}. Interchanging \(s\) and \(1-s\) merely interchanges the two greatest common divisors, so~\eqref{eq:twogcd} holds for the original \(s\) as well.

Conversely, if~\eqref{eq:force} holds, the count greater than two constructed above must be three. Thus \(k(u,v)\) takes exactly the values \(0,1,2,3\), which give four distinct correlation values by~\eqref{eq:range}.
\end{proof}

Lemma~\ref{lem:counts} allows both \(u\) and \(v\) to vary. When \(g>1\), the four values in~\eqref{eq:union} could, in principle, come from different decimated sequences. To prove that each sequence gives all four values, we must fix \(u=\psi^\ell\) in~\eqref{eq:red} and obtain all four root counts by varying \(v\) alone. This is the content of the next lemma.

\begin{lemma}\label{lem:fixed-offset}
Suppose that \(2\le s\le q\) and that~\eqref{eq:force} holds. Then for every \(\ell\) with \(0\le\ell<g\),
\[
\{k(\psi^\ell,v):v\in\F_{q^2}^*\}=\{0,1,2,3\}.
\]
\end{lemma}
\begin{proof}
Assume~\eqref{eq:force} and fix \(u=\psi^\ell\) with \(0\le\ell<g\). We keep the original \(s\) and this \(u\) throughout the proof. By Lemma~\ref{lem:counts}, condition~\eqref{eq:force} implies~\eqref{eq:twogcd}. As in Case~2 of the proof of that lemma, let \(\alpha=\psi^{q-1}\).

We first find \(v\ne0\) for which \eqref{eq:roots} has three roots.
\begin{enumerate}
\item[(i)] If \(\ell=0\), then \(u=1\). We first require \(-1\) to be a root of~\eqref{eq:roots}. Since \(s+(1-s)=1\) is odd, one of the integers \(s\) and \(1-s\) is even and the other is odd. Hence \((-1)^{1-s}=-(-1)^s\). Substituting \(z=-1\) gives \(0=(-1)^s+(-1)^{1-s}=v-\bar v\). Thus \(-1\) is a root if and only if \(v\in\F_q\). For such a \(v\), equation~\eqref{eq:roots} becomes \(z^s+z^{1-s}=v(1+z)\). Conjugating this equation and using \(\bar z=z^{-1}\) and \(\bar v=v\), we see that the inverse of every root in \(U\) is again a root. It therefore suffices to prescribe one more root \(z_0\in U\setminus\{1,-1\}\), since \(z_0\) and \(z_0^{-1}\) will then be distinct. Indeed, \(z_0=z_0^{-1}\) would imply \(z_0^2=1\), contrary to \(z_0\ne\pm1\). Substituting \(z=z_0\) and dividing by \(1+z_0\ne0\) determines \(v\) uniquely as \[v=\frac{z_0^s+z_0^{1-s}}{1+z_0}=\frac{z_0^{1-s}(z_0^{2s-1}+1)}{1+z_0}.\] We must check that this value lies in \(\F_q\) and that \(z_0\) can be chosen to make \(v\ne0\). For the first assertion, we have \[ \bar v=\frac{z_0^{-s}+z_0^{s-1}}{1+z_0^{-1}}=\frac{z_0^{1-s}+z_0^s}{1+z_0}=v.\] For the second, the factored numerator shows that \(v=0\) precisely when \(z_0^{2s-1}=-1\). The equation \(z^{2s-1}=-1\) has the solution \(-1\) and hence exactly \(g\) solutions in \(U\) by~\eqref{eq:zero} with \(u=1\). Since \(1\) is not a solution, exactly \(g-1\) of the \(q-1\) elements of \(U\setminus\{1,-1\}\) are excluded. This leaves \[(q-1)-(g-1)=q-g\ge\frac{q-1}{2}>0\] choices for \(z_0\), where we used \(g\le(q+1)/2\). For any such choice, the formula for \(v\) gives \(v\in\F_q^*\), and \(-1,z_0,z_0^{-1}\) are three distinct roots of~\eqref{eq:roots}.
\item[(ii)] If \(0<\ell<g\), then \(\bar u/u=\alpha^\ell\ne\pm1\), since \(-1=\alpha^{(q+1)/2}\) and \(0<\ell<g\le(q+1)/2\). We use~\eqref{eq:factor} with \(\rho/\sigma=\bar u/u\), distinguishing the two possibilities in~\eqref{eq:twogcd}. To obtain two roots from one factor, we set the right-hand side of the power equation with even exponent equal to \(1\). The condition on \(\rho/\sigma\) then determines the other right-hand side, which is different from \(1\) and \(-1\).
\begin{itemize}
\item If \(s\) is even, then \(\gcd(s,q+1)=2\) and \(\gcd(1-s,q+1)=1\). Take \(\rho=1\), \(\sigma=u/\bar u\) and \(v=u\). The roots of \(z^s=1\) are \(1\) and \(-1\). The equation \(z^{1-s}=\sigma\) has exactly one root, different from \(1\) and \(-1\) since \(\sigma\ne\pm1\).
\item If \(s\) is odd, then \(\gcd(s,q+1)=1\) and \(\gcd(1-s,q+1)=2\). Take \(\rho=\bar u/u\), \(\sigma=1\) and \(v=\bar u\). Now \(z^{1-s}=1\) has the two roots \(1,-1\), and \(z^s=\rho\) has exactly one root, different from both since \(\rho\ne\pm1\).
\end{itemize}
\end{enumerate}

Thus for every \(\ell\) with \(0\le\ell<g\), we have found \(v\ne0\) such that~\eqref{eq:roots} has three distinct roots, and~\eqref{eq:force} excludes any further root. Case~1 of the proof of Lemma~\ref{lem:counts} applies to every fixed \(u\ne0\) and gives the count zero. The argument in Case~4 of the same proof now gives the count one for this same \(u\). It remains to obtain exactly two roots for this fixed \(u\).

Consider the \(q+1\) lines \(\mathcal L_{u,t}\), \(t\in U\), defined in Definition~\ref{def:lines}. By Lemma~\ref{lem:lines}, exactly \(k(u,0)\) of these lines pass through \(0\). Indeed, \(0\in\mathcal L_{u,t}\) if and only if \(ut^s+\bar u t^{1-s}=0\), and the number of solutions of this equation in \(U\) is precisely \(k(u,0)\). Since \(k(u,0)\le g<q+1\) by~\eqref{eq:zero}, we can choose \(z\in U\) such that \(0\notin\mathcal L_{u,z}\). Thus every \(v\in\mathcal L_{u,z}\) is nonzero.

By Definition~\ref{def:lines}, for every \(v\in\mathcal L_{u,z}\), we have \(v+\bar v z=uz^s+\bar u z^{1-s}\). Hence \(z\) is a root of~\eqref{eq:roots}. Moreover, an element \(t\in U\setminus\{z\}\) is another root of~\eqref{eq:roots} if and only if \(v\in\mathcal L_{u,t}\). Therefore, to obtain exactly two roots, it suffices to find a point \(v\in\mathcal L_{u,z}\) through which exactly one of the other \(q\) lines \(\mathcal L_{u,t}\), \(t\in U\setminus\{z\}\), passes.

To this end, we count the number of ordered pairs \((v,t)\) satisfying \(t\in U\setminus\{z\}\) and  \(v\in\mathcal L_{u,z}\cap\mathcal L_{u,t}\) in two ways.

On the one hand, fix \(v\in\mathcal L_{u,z}\). By Lemma~\ref{lem:lines}, exactly \(k(u,v)\) of the \(q+1\) lines \(\mathcal L_{u,t}\), \(t\in U\), pass through \(v\). Since \(\mathcal L_{u,z}\) is one of these lines and \(t\ne z\), there are exactly \(k(u,v)-1\) choices of \(t\). Summing over all \(v\in\mathcal L_{u,z}\), we obtain \(\sum_{v\in\mathcal L_{u,z}}(k(u,v)-1)\) ordered pairs.

On the other hand, fix \(t\in U\setminus\{z\}\). For this \(t\), the number of choices of \(v\) is \(|\mathcal L_{u,z}\cap\mathcal L_{u,t}|\). Since \(t\ne z\), Lemma~\ref{lem:lines} shows that \(\mathcal L_{u,z}\) and \(\mathcal L_{u,t}\) meet in exactly one point. Thus each \(t\in U\setminus\{z\}\) contributes exactly one ordered pair \((v,t)\). In particular, if two distinct lines \(\mathcal L_{u,t_1}\) and \(\mathcal L_{u,t_2}\) meet \(\mathcal L_{u,z}\) at the same point \(v\), we count both \((v,t_1)\) and \((v,t_2)\), since \(t_1\ne t_2\). Summing over \(t\in U\setminus\{z\}\), we obtain \(\sum_{t\in U\setminus\{z\}}|\mathcal L_{u,z}\cap\mathcal L_{u,t}|\) ordered pairs. This sum has \(q\) terms, each equal to \(1\), and hence equals \(q\).

Equating the two counts gives
\[
\sum_{v\in\mathcal L_{u,z}}\bigl(k(u,v)-1\bigr)=\sum_{t\in U\setminus\{z\}}|\mathcal L_{u,z}\cap\mathcal L_{u,t}|=q.
\]

Since \(z\) is a root of~\eqref{eq:roots} for every \(v\in\mathcal L_{u,z}\), we have \(k(u,v)\ge1\). Also, \(u\ne0\) and \(v\ne0\), so~\eqref{eq:force} gives \(k(u,v)\le3\). Thus each summand \(k(u,v)-1\) on the left-hand side is \(0\), \(1\), or \(2\). If no point \(v\in\mathcal L_{u,z}\) gave \(k(u,v)=2\), every summand would be either \(0\) or \(2\). The sum would then be even, contrary to the oddness of \(q\). Consequently, there exists \(v\in\mathcal L_{u,z}\) such that \(k(u,v)-1=1\), that is, \(k(u,v)=2\). Exactly one other line \(\mathcal L_{u,t}\), with \(t\ne z\), passes through this point, and \(z\) and \(t\) are the only two roots of~\eqref{eq:roots}.

We have now obtained all four values \(0,1,2,3\) for the same fixed \(u=\psi^\ell\). Since \(\ell\) was arbitrary, we conclude that
\[
\{k(\psi^\ell,v):v\in\F_{q^2}^*\}=\{0,1,2,3\}
\]
for every \(0\le\ell<g\). This completes the proof.
\end{proof}

We next determine which \(s\) can satisfy~\eqref{eq:force}. Suppose that the set in~\eqref{eq:union} has exactly four elements. By~\eqref{eq:conj}, we may choose the even representative among \(s\) and \(1-s\) modulo \(q+1\) and denote it by \(s\).

By Lemma~\ref{lem:counts}, \(2\le s\le q\) and both~\eqref{eq:force} and~\eqref{eq:twogcd} hold. Since \(s\) and \(q+1\) are even, we have \(\gcd(s,q+1)=2\) and \(\gcd(1-s,q+1)=1\). The second equality shows that \(1-s\) is invertible modulo \(q+1\). Thus the congruence \(r(1-s)\equiv s\pmod{q+1}\) is equivalent to \(r\equiv s(1-s)^{-1}\pmod{q+1}\). Since \(\{0,\ldots,q\}\) is a complete residue system modulo \(q+1\), there exists a unique integer \(r\in\{0,\ldots,q\}\) satisfying this congruence.

Since \(U\) is a cyclic group of order \(q+1\) and \(\gcd(1-s,q+1)=1\), the map \(z\mapsto z^{1-s}\) is a permutation of \(U\). For \(t=z^{1-s}\), we have \(t^r=z^{r(1-s)}=z^s\) and \(t^{r+1}=z^sz^{1-s}=z\). Substitution into~\eqref{eq:roots} gives
\begin{equation}\label{eq:normal}
ut^r+\bar u t-v-\bar v t^{r+1}=0,\qquad t\in U.
\end{equation}
Each root \(z\) of~\eqref{eq:roots} gives exactly one root \(t\) of~\eqref{eq:normal}, and \(z=t^{r+1}\) recovers the original root. It follows from~\eqref{eq:force} that for all \(u,v\in\F_{q^2}^*\), equation~\eqref{eq:normal} has at most three distinct roots in \(U\).

To determine the greatest common divisors of \(r\), \(r+1\) and \(r-1\) with \(q+1\), observe that
\[
\begin{aligned}
r(1-s)&\equiv s\pmod{q+1},\\
(r+1)(1-s)&\equiv s+(1-s)=1\pmod{q+1},\\
(r-1)(1-s)&\equiv s-(1-s)=2s-1\pmod{q+1}.
\end{aligned}
\]
Since \(1-s\) is relatively prime to \(q+1\), multiplying an integer by \(1-s\) leaves its greatest common divisor with \(q+1\) unchanged. Taking greatest common divisors in the three congruences and using~\eqref{eq:g} gives
\begin{equation}\label{eq:gcd}
\gcd(r,q+1)=2,\qquad \gcd(r+1,q+1)=1,\qquad \gcd(r-1,q+1)=g.
\end{equation}
In particular, \(\gcd(r,q+1)=2<q+1\), so \(r\) is even and nonzero. Since \(q\) is odd and \(r\le q\), this gives \(2\le r\le q-1\).

Recall that \(g\le(q+1)/2\). When \(g=(q+1)/2\), we shall determine \(s\) directly from~\eqref{eq:g} in the proof of Theorem~\ref{th:main}. When \(g<(q+1)/2\), our aim is to show that \(r=2\) or \(r=q-1\). For \(q=3\), the bounds on \(r\) already give \(r=2\). Throughout Lemmas~\ref{lem:prescribed-root}--\ref{lem:low}, we therefore assume \(q\ge5\) and \(g<(q+1)/2\).

To use the bound of three roots, we first choose \(u,v\) so that \(1\) is a root of~\eqref{eq:normal}. Substituting \(t=1\) shows that this is equivalent to \(u+\bar u=v+\bar v\). If \(uv\ne0\), there can then be at most two other roots.

By~\eqref{eq:gcd}, the equation \(t^r=1\) has exactly two roots in \(U\), namely \(1\) and \(-1\). For the remaining \(q-1\) elements of \(U\), we define
\[
h_t=\frac{t-1}{t^r-1},\qquad t\in U\setminus\{1,-1\}.
\]
We also define
\begin{equation}\label{eq:R}
\mathcal R=\{t\in U\setminus\{1,-1\}:t^{r-1}\ne1\}.
\end{equation}
The restriction \(t^{r-1}\ne1\) will allow us to rule out \(v=0\) in the proof of the following lemma. The following lemma establishes a connection between the roots of~\eqref{eq:normal} and the points \((t,h_t)\) lying on a line, and determines the cardinality of \(\mathcal R\).

For the next lemma, recall that \(q\ge5\) is an odd prime power, \(g<(q+1)/2\), \(s\) is even, and the set in~\eqref{eq:union} has exactly four elements. As above, \(r\) denotes the unique integer in \(\{0,\ldots,q\}\) satisfying \(r(1-s)\equiv s\pmod{q+1}\). In particular, \(r\) is even, \(2\le r\le q-1\), and~\eqref{eq:gcd} holds.

\begin{lemma}\label{lem:prescribed-root} 
Let \(u,v\in\F_{q^2}\) satisfy \((u,v)\ne(0,0)\) and \(u+\bar u=v+\bar v\). For \(t\in U\setminus\{1,-1\}\), \(t\) is a root of~\eqref{eq:normal} if and only if \((t,h_t)\) lies on the line \(u-\bar v X+(\bar u-\bar v)Y=0\) in \(\F_{q^2}^2\). If this line contains \((a,h_a)\) for some \(a\in\mathcal R\), then \(uv\ne0\) and the line contains at most one further point \((t,h_t)\) with \(t\in U\setminus\{1,-1,a\}\). Moreover,
\begin{equation}\label{eq:size}
|\mathcal R|=q-g\ \ge\ \frac{3(q+1)}4-1\ >\ \frac{q+1}{2}.
\end{equation}
\end{lemma}

\begin{proof}
At \(t=1\), equation~\eqref{eq:normal} reads \(u+\bar u-v-\bar v=0\), which holds by hypothesis. For \(t\in U\setminus\{1,-1\}\), we can therefore subtract \(u+\bar u-v-\bar v\) from the left-hand side of~\eqref{eq:normal} without changing its value. This gives
\begin{align*}
ut^r+\bar u t-v-\bar v t^{r+1}=(ut^r+\bar u t-v-\bar v t^{r+1})-(u+\bar u-v-\bar v)=(u-\bar v t)(t^r-1)+(\bar u-\bar v)(t-1).
\end{align*}
Since \(t^r-1\ne0\), dividing by \(t^r-1\) shows that \(t\) is a root of~\eqref{eq:normal} if and only if
\[
u-\bar v t+(\bar u-\bar v)h_t=0.
\]
This is precisely the condition that the point \((X,Y)=(t,h_t)\) lie on the line \(u-\bar v X+(\bar u-\bar v)Y=0\). The coefficients of \(X\) and \(Y\) cannot both vanish, since that would imply \(u=v=0\).

Suppose now that the line contains \((a,h_a)\) with \(a\in\mathcal R\). Then \(a\) is a root of~\eqref{eq:normal}. Since the substitution \(t=z^{1-s}\) permutes \(U\), condition~\eqref{eq:force} implies that~\eqref{eq:normal} has at most three distinct roots in \(U\) whenever \(u\ne0\) and \(v\ne0\). So far we have assumed only that \((u,v)\ne(0,0)\). We now use \(a\in\mathcal R\) to exclude each of the two cases in which one coefficient vanishes.

If \(u=0\), then \(v\ne0\) and \(\bar v=-v\), since \(u+\bar u=v+\bar v\). Equation~\eqref{eq:normal} at \(t=a\) becomes \(v(a^{r+1}-1)=0\). Thus \(a^{r+1}=1\), which forces \(a=1\) by~\eqref{eq:gcd}, contrary to \(a\in\mathcal R\). If \(v=0\), then \(u\ne0\) and \(\bar u=-u\). Equation~\eqref{eq:normal} at \(t=a\) now becomes \(ua(a^{r-1}-1)=0\), contrary to \(a^{r-1}\ne1\). Hence \(uv\ne0\).

The equation already has the two distinct roots \(1\) and \(a\). Each further point \((t,h_t)\) on the line with \(t\in U\setminus\{1,-1,a\}\) gives a different root. Since there are at most three roots in all, there is at most one such point. We have excluded \(-1\) from the definition of \(h_t\) only because its denominator vanishes there.

Finally, by~\eqref{eq:gcd}, the equation \(t^{r-1}=1\) has exactly \(g\) roots in \(U\). These include \(1\) and exclude \(-1\), since \(r-1\) is odd. Removing these \(g\) roots and also \(-1\) from \(U\) gives \(|\mathcal R|=(q+1)-g-1=q-g\). Since \(g\) is an odd divisor of \(q+1\) and \(g<(q+1)/2\), the integer \((q+1)/g\) is even and greater than two. Hence \((q+1)/g\ge4\), so \(g\le(q+1)/4\). It follows that \(|\mathcal R|\ge q-\frac{q+1}{4}>\frac{q+1}{2}\), where the last inequality follows from \(q\ge5\).
\end{proof}

We will use~\eqref{eq:size} later to compare the number of roots of a polynomial with its degree (see Case~1 in the proof of Lemma~\ref{lem:low} and Case~1 in the proof of necessity for Theorem~\ref{th:main}). Fix \(a\in\mathcal R\). The following lemma shows that as \(b\) ranges over \(U\setminus\{1,-1,a\}\), the \(q-2\) slopes of the lines joining \((a,h_a)\) to \((b,h_b)\) are distinct and satisfy a common polynomial equation of degree \(q\).

\begin{lemma}\label{lem:slope}
Let \(q\ge5\) be an odd prime power and suppose that \(g<(q+1)/2\). Assume that the set in~\eqref{eq:union} has exactly four elements and that \(s\) is even. Let \(r\) be the unique integer in \(\{0,\ldots,q\}\) satisfying \(r(1-s)\equiv s\pmod{q+1}\). Fix \(a\in\mathcal R\). The \(q-2\) slopes
\[
\lambda_{ab}=\frac{h_b-h_a}{b-a},\qquad b\in U\setminus\{1,-1,a\},
\]
are distinct roots of \(X^q+aX-(h_a-1)\).
\end{lemma}

\begin{proof}
We first use conjugation to find an equation satisfied by every slope. We then show that two equal slopes would give four roots of~\eqref{eq:normal}. For \(t\in U\setminus\{1,-1\}\), we have \(\bar t=t^{-1}\). Since \((t^r-1)h_t=t-1\), conjugation gives
\[
\overline{h_t}=\frac{t^{-1}-1}{t^{-r}-1}=t^{r-1}h_t=\frac{t-1+h_t}{t}=1+\frac{h_t-1}{t}.
\]
Using this identity for \(a\) and \(b\) yields
\begin{align*}
\lambda_{ab}^q
&=\frac{\overline{h_b}-\overline{h_a}}{\bar b-\bar a}=\frac{(h_b-1)/b-(h_a-1)/a}{1/b-1/a}\\
&=\frac{b(h_a-1)-a(h_b-1)}{b-a}\\
&=\frac{(b-a)(h_a-1)-a(h_b-h_a)}{b-a}=h_a-1-a\lambda_{ab}.
\end{align*}
Equivalently, \(\lambda_{ab}^q+a\lambda_{ab}-(h_a-1)=0\). Thus each slope \(\lambda_{ab}\) is a root of \(X^q+aX-(h_a-1)\).

Suppose now that distinct \(b,b'\in U\setminus\{1,-1,a\}\) give the same slope \(\lambda=\lambda_{ab}=\lambda_{ab'}\). The line of slope \(\lambda\) through \((a,h_a)\) has equation
\[
Y-h_a=\lambda(X-a),\qquad\text{or equivalently}\qquad Y=\lambda X+(h_a-a\lambda).
\]
The identity just proved gives \(\bar\lambda=\lambda^q=h_a-1-a\lambda\). Adding \(1\) to both sides shows that the intercept \(h_a-a\lambda\) equals \(1+\bar\lambda\). Since the line contains both \((b,h_b)\) and \((b',h_{b'})\), we have
\[
h_t=\lambda t+1+\bar\lambda\qquad(t=a,b,b').
\]
Substituting \(h_t=(t-1)/(t^r-1)\) and clearing the denominator gives \(t-1=(\lambda t+1+\bar\lambda)(t^r-1)\), or 
\begin{equation}\label{eq:repeat}
(1+\bar\lambda)t^r-(1+\lambda)t-\bar\lambda+\lambda t^{r+1}=0.
\end{equation}
The identity before expansion also holds at \(t=1\), since both sides then vanish. Hence~\eqref{eq:repeat} has the four distinct roots \(1,a,b,b'\) in \(U\).

The coefficients of \(t^r\) and \(t\) in~\eqref{eq:repeat} are negatives of each other's conjugates. To make them conjugates as in~\eqref{eq:normal}, multiply the equation by a nonzero element \(\eta\) with \(\bar\eta=-\eta\). We can take \(\eta=\psi-\bar\psi\), since \(\psi\notin\F_q\). Set \(u=\eta(1+\bar\lambda)\) and \(v=\eta\bar\lambda\). Their conjugates are \(\bar u=-\eta(1+\lambda)\) and \(\bar v=-\eta\lambda\). Thus multiplying~\eqref{eq:repeat} by \(\eta\) gives exactly \(ut^r+\bar u t-v-\bar v t^{r+1}=0\). These same coefficients also give the line in Lemma~\ref{lem:prescribed-root}. Indeed,
\[
u+\bar u=\eta(\bar\lambda-\lambda)=v+\bar v
\]
and
\[
u-\bar v X+(\bar u-\bar v)Y=\eta(1+\bar\lambda+\lambda X-Y).
\]
Since \(\eta\ne0\), setting this expression equal to zero gives precisely the line \(Y=\lambda X+1+\bar\lambda\) through the three points.

If \(u=0\), then \(\lambda=-1\) and~\eqref{eq:repeat} reduces to \(t^{r+1}=1\). Its only root in \(U\) is \(1\) by~\eqref{eq:gcd}, contrary to \(a\ne1\). If \(v=0\), then \(\lambda=0\) and the equation reduces to \(t^r=t\), contrary to \(a^{r-1}\ne1\). Thus \(uv\ne0\), and the four roots contradict~\eqref{eq:force} because the substitution \(t=z^{1-s}\) is bijective on \(U\). The \(q-2\) slopes must therefore be distinct.
\end{proof}

For fixed \(a\in\mathcal R\), the \(q-2\) slopes in Lemma~\ref{lem:slope} give \(q-2\) distinct linear factors of \(X^q+aX-(h_a-1)\). Their product therefore divides this polynomial. Both the polynomial and the product are monic. The quotient is therefore monic of degree \(q-(q-2)=2\). Denote it by \(f_a\), so
\begin{equation}\label{eq:quot}
X^q+aX-(h_a-1)=f_a(X)\prod_{t\in U\setminus\{1,-1,a\}}(X-\lambda_{at}).
\end{equation}
For distinct \(a,b\in\mathcal R\), the slope \(\lambda_{ab}=\lambda_{ba}\) is a root of both \(X^q+aX-(h_a-1)\) and \(X^q+bX-(h_b-1)\). By differentiating the two factorizations and comparing the resulting products at this common root, we obtain the following relation between \(f_a(\lambda_{ab})\) and \(f_b(\lambda_{ab})\).

\begin{lemma}\label{lem:skew}
Let \(q\ge5\) be an odd prime power and suppose that \(g<(q+1)/2\). Assume that the set in~\eqref{eq:union} has exactly four elements and that \(s\) is even. Let \(r\) be the unique integer in \(\{0,\ldots,q\}\) satisfying \(r(1-s)\equiv s\pmod{q+1}\). For distinct \(a,b\in\mathcal R\),
\begin{equation}\label{eq:skew}
(a^2-1) f_a(\lambda_{ab})=-(b^2-1)f_b(\lambda_{ab}).
\end{equation}
\end{lemma}

\begin{proof}
Write \(S=U\setminus\{1,-1,a,b\}\). In the factorization \eqref{eq:quot} for \(a\), separate the factor \(X-\lambda_{ab}\). Since \(\lambda_{ab}=\lambda_{ba}\), the same factor occurs in the factorization for \(b\). The derivative of \(X^q\) is zero in characteristic \(p\). Differentiating the two factorizations and evaluating at \(X=\lambda_{ab}\) gives 
\begin{equation}\label{eq:two-derivatives}
a=f_a(\lambda_{ab})\prod_{t\in S}(\lambda_{ab}-\lambda_{at}),\qquad b=f_b(\lambda_{ab})\prod_{t\in S}(\lambda_{ab}-\lambda_{bt}).
\end{equation}
Indeed, only the derivative of the factor \(X-\lambda_{ab}\) contributes, as all other terms still contain this factor. Since \(a,b\ne0\), none of the factors on the right vanishes.

We compare the two products one factor at a time. For \(t\in S\), the definitions of the slopes give
\[
(t-a)\lambda_{at}=h_t-h_a,\qquad
(t-b)\lambda_{bt}=h_t-h_b,\qquad
(b-a)\lambda_{ab}=h_b-h_a.
\]
Writing \(t-a=(t-b)+(b-a)\) and using these three identities in turn, we obtain
\begin{align*}
(t-a)(\lambda_{ab}-\lambda_{at})
&=\lambda_{ab}(t-a)-(h_t-h_a)\\
&=\lambda_{ab}(t-b)+\lambda_{ab}(b-a)-h_t+h_a\\
&=\lambda_{ab}(t-b)+(h_b-h_a)-h_t+h_a\\
&=\lambda_{ab}(t-b)-(h_t-h_b)\\
&=(t-b)(\lambda_{ab}-\lambda_{bt}).
\end{align*}
Dividing by \((t-b)(\lambda_{ab}-\lambda_{at})\ne0\) gives
\[
\frac{\lambda_{ab}-\lambda_{bt}}{\lambda_{ab}-\lambda_{at}}=\frac{t-a}{t-b}.
\]
Taking the ratio of the two equalities in~\eqref{eq:two-derivatives} and solving for \(f_a(\lambda_{ab})/f_b(\lambda_{ab})\) now yields
\begin{equation}\label{eq:ratio}
\frac{f_a(\lambda_{ab})}{f_b(\lambda_{ab})}
=\frac{a}{b}\prod_{t\in S}\frac{\lambda_{ab}-\lambda_{bt}}{\lambda_{ab}-\lambda_{at}}
=\frac{a}{b}\prod_{t\in S}\frac{t-a}{t-b}.
\end{equation}
To evaluate the last product, put
\[
P(X)=\prod_{t\in U\setminus\{1,-1\}}(X-t)=\frac{X^{q+1}-1}{X^2-1}.
\]
Let \(P'(X)\) denote the formal derivative of \(P(X)\) with respect to \(X\). By the product rule, we have
\[
P'(a)=(a-b)\prod_{t\in S}(a-t),\qquad P'(b)=(b-a)\prod_{t\in S}(b-t).
\]
Thus
\[
\prod_{t\in S}\frac{t-a}{t-b}=\frac{P'(a)/(a-b)}{P'(b)/(b-a)}=-\frac{P'(a)}{P'(b)}.
\]

Differentiating \((X^2-1)P(X)=X^{q+1}-1\) gives \(2XP(X)+(X^2-1)P'(X)=(q+1)X^q\). Since \(a\in\mathcal R\subset U\setminus\{1,-1\}\), we have \(P(a)=0\) and \(a^q=a^{-1}\). Moreover, \(q+1=1\) in the field because \(\operatorname{char}\mathbb F_{q^2}=p\mid q\). Applying the same argument at \(b\), we get
\[
aP'(a)=\frac{1}{a^2-1},\qquad bP'(b)=\frac{1}{b^2-1}.
\]
Substituting into~\eqref{eq:ratio} gives
\[
\frac{f_a(\lambda_{ab})}{f_b(\lambda_{ab})}=-\frac{aP'(a)}{bP'(b)}=-\frac{b^2-1}{a^2-1},
\]
which proves~\eqref{eq:skew}.
\end{proof}

The identity in Lemma~\ref{lem:skew} involves two points and their common slope. Our goal is a relation \(A(a)=B(a)h_a\) involving only one point, with the same low-degree polynomials \(A,B\) for all \(a\in\mathcal R\). In the proof of Theorem~\ref{th:main}, we will use this relation and the degree bounds on \(A\) and \(B\) to show that when \(g<(q+1)/2\), the only possible values of \(r\) are \(2\) and \(q-1\).

We will rewrite the identity in Lemma~\ref{lem:skew} in the form \(G_a(b,h_b)=-G_b(a,h_a)\) for suitable polynomials \(G_a(X,Y)\). We first show how this relation allows us to represent all the polynomials \(G_a(X,Y)\) by a single skew-symmetric matrix.

\begin{lemma}\label{lem:matrix-representation}
Suppose that \(q\) is odd and that the column vectors \((1,a,a^2,h_a,ah_a)^{\mathsf T}\) (\(a\in\mathcal R\)) span \(\F_{q^2}^{\,5}\), where \({}^{\mathsf T}\) denotes transpose. For each \(a\in\mathcal R\), let \(G_a(X,Y)\in\F_{q^2}[X,Y]\) be a linear combination of \(1,X,X^2,Y,XY\). Suppose that
\[
G_a(b,h_b)=-G_b(a,h_a)\qquad\text{for all }a,b\in\mathcal R.
\]
Then there exists a unique skew-symmetric \(5\times5\) matrix \(M\) over \(\F_{q^2}\) such that
\[
G_a(X,Y)=(1,a,a^2,h_a,ah_a)M(1,X,X^2,Y,XY)^{\mathsf T} \qquad(a\in\mathcal R).
\]
\end{lemma}
\begin{proof}
Choose \(a_1,\ldots,a_5\in\mathcal R\) such that the five vectors
\[
(1,a_i,a_i^2,h_{a_i},a_i h_{a_i})^{\mathsf T}, \qquad 1\le i\le5,
\]
form a basis of \(\F_{q^2}^{\,5}\).

Since each \(G_a(X,Y)\) is a linear combination of \(1,X,X^2,Y,XY\), we first seek a \(5\times5\) matrix \(M\) over \(\F_{q^2}\) satisfying
\begin{equation}\label{eq:matrix}
G_{a_i}(X,Y)=(1,a_i,a_i^2,h_{a_i},a_i h_{a_i})M(1,X,X^2,Y,XY)^{\mathsf T},\qquad 1\le i\le5.
\end{equation}
For each \(i\), write
\[
G_{a_i}(X,Y)=\nu_{i1}+\nu_{i2}X+\nu_{i3}X^2+\nu_{i4}Y+\nu_{i5}XY.
\]
The monomials \(1,X,X^2,Y,XY\) are linearly independent over \(\F_{q^2}\) in the polynomial ring \(\F_{q^2}[X,Y]\). Indeed, suppose that
\[
(b_1+b_2X+b_3X^2)+(b_4+b_5X)Y=0
\]
as a polynomial in \(X,Y\). Viewing it as a polynomial in \(Y\) with coefficients in \(\F_{q^2}[X]\), we see that both its constant term \(b_1+b_2X+b_3X^2\) and its coefficient of \(Y\), \(b_4+b_5X\), must be zero polynomials in \(X\). Comparing the powers of \(X\) gives \(b_1=\cdots=b_5=0\). Thus the five coefficients of \(G_{a_i}\) are uniquely determined. On the right-hand side of~\eqref{eq:matrix}, the five entries of \((1,a_i,a_i^2,h_{a_i},a_i h_{a_i})M\) multiply \(1,X,X^2,Y,XY\), respectively. Equating these entries to the corresponding coefficients of \(G_{a_i}\) gives
\[
(1,a_i,a_i^2,h_{a_i},a_i h_{a_i})M=(\nu_{i1},\nu_{i2},\nu_{i3},\nu_{i4},\nu_{i5}).
\]
Writing these five row equations together, we obtain \(VM=N\), where \(N=(\nu_{ij})_{1\le i,j\le5}\) and
\[
V=
\begin{pmatrix}
1&a_1&a_1^2&h_{a_1}&a_1h_{a_1}\\
1&a_2&a_2^2&h_{a_2}&a_2h_{a_2}\\
1&a_3&a_3^2&h_{a_3}&a_3h_{a_3}\\
1&a_4&a_4^2&h_{a_4}&a_4h_{a_4}\\
1&a_5&a_5^2&h_{a_5}&a_5h_{a_5}
\end{pmatrix}.
\]
The rows of \(V\) are the transposes of the five basis vectors chosen above. They are linearly independent, whence \(V\) is invertible. More explicitly, if \(M=(m_{ij})\), then for each \(1\le j\le5\) its \(j\)-th column must satisfy
\[
V(m_{1j},m_{2j},m_{3j},m_{4j},m_{5j})^{\mathsf T} =(\nu_{1j},\nu_{2j},\nu_{3j},\nu_{4j},\nu_{5j})^{\mathsf T}.
\]
Multiplying by \(V^{-1}\) determines this column uniquely. Doing this for \(j=1,\ldots,5\) gives \(M=V^{-1}N\). Conversely, this matrix satisfies \(VM=N\), and comparison of coefficients gives~\eqref{eq:matrix}. Thus the same matrix \(M\) exists and is unique for all five chosen points.

We next show that \(M\) is skew-symmetric. The \(i\)-th row of \(V\) is \((1,a_i,a_i^2,h_{a_i},a_i h_{a_i})\), and the \(j\)-th column of \(V^{\mathsf T}\) is the transpose of the \(j\)-th row of \(V\). Substituting \((X,Y)=(a_j,h_{a_j})\) into~\eqref{eq:matrix} and using the assumed identity for \(G_{a_i}\) and \(G_{a_j}\) gives
\[
(VMV^{\mathsf T})_{ij}=G_{a_i}(a_j,h_{a_j})=-G_{a_j}(a_i,h_{a_i})=-(VMV^{\mathsf T})_{ji}.
\]
This holds for all \(1\le i,j\le5\), including \(i=j\), since \(G_{a_i}(a_i,h_{a_i})=0\). Indeed, taking \(a=b=a_i\) in the assumed identity gives \(2G_{a_i}(a_i,h_{a_i})=0\), and \(2\ne0\) in \(\F_{q^2}\) because \(q\) is odd. Hence \(VMV^{\mathsf T}=-(VMV^{\mathsf T})^{\mathsf T}\). Transposing the product in reverse order gives \((VMV^{\mathsf T})^{\mathsf T}=VM^{\mathsf T}V^{\mathsf T}\). Moving both terms to the left and factoring out \(V\) and \(V^{\mathsf T}\) yields \(V(M+M^{\mathsf T})V^{\mathsf T}=0\). Multiplying by \(V^{-1}\) on the left and by \((V^{\mathsf T})^{-1}\) on the right gives
\[
M+M^{\mathsf T}=0.
\]
Thus \(M\) is skew-symmetric.

We now show that the same matrix \(M\) represents \(G_a(X,Y)\) for every \(a\in\mathcal R\). For any \(a\in\mathcal R\) and \(1\le i\le5\), by the assumed identity \(G_a(a_i,h_{a_i})=-G_{a_i}(a,h_a)\) and~\eqref{eq:matrix}, we have
\[
\begin{aligned}
G_a(a_i,h_{a_i})
&=-G_{a_i}(a,h_a)=- (1,a_i,a_i^2,h_{a_i},a_i h_{a_i})M(1,a,a^2,h_a,ah_a)^{\mathsf T}\\
&=- (1,a,a^2,h_a,ah_a)M^{\mathsf T}(1,a_i,a_i^2,h_{a_i},a_i h_{a_i})^{\mathsf T}\\
&=(1,a,a^2,h_a,ah_a)M(1,a_i,a_i^2,h_{a_i},a_i h_{a_i})^{\mathsf T},
\end{aligned}
\]
where the last equality follows from \(M^{\mathsf T}=-M\).

Fix \(a\in\mathcal R\). Since \(G_a(X,Y)\) is a linear combination of \(1,X,X^2,Y,XY\), we can write the difference of the two polynomials explicitly as
\[
\begin{aligned}
G_a(X,Y)-(1,a,a^2,h_a,ah_a)M(1,X,X^2,Y,XY)^{\mathsf T}=\delta_1+\delta_2X+\delta_3X^2+\delta_4Y+\delta_5XY,
\end{aligned}
\]
where the \(\delta_j\) may depend on \(a\) but are independent of \(X\) and \(Y\). Substituting \(X=a_1\) and \(Y=h_{a_1}\), the preceding calculation gives
\begin{align*}
0=G_a(a_1,h_{a_1})-(1,a,a^2,h_a,ah_a)M(1,a_1,a_1^2,h_{a_1},a_1h_{a_1})^{\mathsf T}=\delta_1+a_1\delta_2+a_1^2\delta_3+h_{a_1}\delta_4+a_1h_{a_1}\delta_5.
\end{align*}
Repeating this substitution with the other four points gives the five equations
\[
\delta_1+a_i\delta_2+a_i^2\delta_3+h_{a_i}\delta_4+a_i h_{a_i}\delta_5=0,\qquad 1\le i\le5.
\]
The coefficients in the \(i\)-th equation form exactly the \(i\)-th row of \(V\). Thus the five equations have the matrix form 
\[
V(\delta_1,\delta_2,\delta_3,\delta_4,\delta_5)^{\mathsf T}=(0,0,0,0,0)^{\mathsf T}.
\]
Since \(V\) is invertible, multiplication by \(V^{-1}\) gives \(\delta_1=\cdots=\delta_5=0\). Hence the difference is the zero polynomial for every \(a\in\mathcal R\), and we obtain
\begin{equation}\label{eq:allM}
G_a(X,Y)=(1,a,a^2,h_a,ah_a)M(1,X,X^2,Y,XY)^{\mathsf T}\qquad(a\in\mathcal R).
\end{equation}

Any matrix satisfying~\eqref{eq:allM} must also satisfy~\eqref{eq:matrix} for the five chosen points. Since~\eqref{eq:matrix} determines \(M\) uniquely, the proof is complete.
\end{proof}

We now construct \(A\) and \(B\). The relation \(A(a)=B(a)h_a\) gives \((a^r-1)A(a)=(a-1)B(a)\) for \(a\in\mathcal R\). The latter identity holds automatically at \(a=1\). Since \(r\) is even, the extra condition \(B(-1)=0\) makes it hold at \(a=-1\) as well. These two additional roots will be used in the degree comparison in the proof of Theorem~\ref{th:main}.

\begin{lemma}\label{lem:low}
Let \(q\ge5\) be an odd prime power and suppose that \(g<(q+1)/2\). Assume that the set in~\eqref{eq:union} has exactly four elements and that \(s\) is even. Let \(r\) be the unique integer in \(\{0,\ldots,q\}\) satisfying \(r(1-s)\equiv s\pmod{q+1}\). There exist polynomials \(A,B\in\F_{q^2}[X]\) satisfying 
\begin{equation}\label{eq:AB}
\deg A\le3,\quad \deg B\le2,\quad B\ne0,\quad B(-1)=0,\qquad A(a)=B(a)h_a\quad(a\in\mathcal R).
\end{equation}
\end{lemma}

\begin{proof}
We consider whether the column vectors
\[
(1,a,a^2,h_a,ah_a)^{\mathsf T},\qquad a\in\mathcal R,
\]
span \(\F_{q^2}^{\,5}\), where \({}^{\mathsf T}\) denotes transpose. If they do not span this space, a linear relation among the five coordinates gives the desired polynomials directly.

\textbf{Case 1. The vectors \((1,a,a^2,h_a,ah_a)^{\mathsf T}\), \(a\in\mathcal R\), do not span \(\F_{q^2}^{\,5}\).} In this case, the matrix whose columns are \((1,a,a^2,h_a,ah_a)^{\mathsf T}\), \(a\in\mathcal R\), has rank less than five. Hence its five rows are linearly dependent. Thus there exist \(\gamma_0,\ldots,\gamma_4\in\F_{q^2}\), not all zero, such that
\[
\gamma_0+\gamma_1a+\gamma_2a^2+\gamma_3h_a+\gamma_4ah_a=0\qquad(a\in\mathcal R).
\]
Equivalently,
\[
\gamma_0+\gamma_1a+\gamma_2a^2=-(\gamma_3+\gamma_4a)h_a \qquad(a\in\mathcal R).
\]

We claim that \(\gamma_3\) and \(\gamma_4\) cannot both be zero. Otherwise, the polynomial \(\gamma_0+\gamma_1X+\gamma_2X^2\) would vanish at every element of \(\mathcal R\). Since \(|\mathcal R|>2\) by~\eqref{eq:size}, this polynomial of degree at most two must be identically zero. Hence \(\gamma_0=\gamma_1=\gamma_2=0\), a contradiction.

To ensure that \(B(-1)=0\), we multiply both sides of the identity \(\gamma_0+\gamma_1a+\gamma_2a^2=-(\gamma_3+\gamma_4a)h_a\) by \(a+1\) and take
\[
\begin{aligned}
A(X)&=(X+1)(\gamma_0+\gamma_1X+\gamma_2X^2),\\ B(X)&=-(X+1)(\gamma_3+\gamma_4X).
\end{aligned}
\]
Then \(\deg A\le3\), \(\deg B\le2\), \(B\ne0\), \(B(-1)=0\), and
\[
A(a)=B(a)h_a\qquad(a\in\mathcal R).
\]
Thus~\eqref{eq:AB} holds.

\textbf{Case 2. The vectors \((1,a,a^2,h_a,ah_a)^{\mathsf T}\), \(a\in\mathcal R\), span \(\F_{q^2}^{\,5}\).} In this case, we take \(B(X)=X^2-1\). It therefore suffices to construct a polynomial \(A\) of degree at most three such that \(A(a)=(a^2-1)h_a\) for every \(a\in\mathcal R\).

We first rewrite the identity in Lemma~\ref{lem:skew} in terms of the coordinates of the two points. For distinct \(a,b\in\mathcal R\), we have \((a^2-1)f_a(\lambda_{ab})=-(b^2-1)f_b(\lambda_{ba})\). Substituting \(\lambda_{ab}=\frac{h_b-h_a}{b-a}\) and \(\lambda_{ba}=\frac{h_a-h_b}{a-b}\) into the above equality gives
\[
(a^2-1)f_a\left(\frac{h_b-h_a}{b-a}\right)=-(b^2-1)f_b\left(\frac{h_a-h_b}{a-b}\right).
\]
Since \(f_a\) and \(f_b\) are quadratic polynomials, we multiply both sides by \((b-a)^2=(a-b)^2\) to clear the denominators and obtain
\[
\begin{aligned}
(a^2-1)(b-a)^2f_a\left(\frac{h_b-h_a}{b-a}\right)=-(b^2-1)(a-b)^2f_b\left(\frac{h_a-h_b}{a-b}\right).
\end{aligned}
\]
Write \(f_a(Z)=Z^2+c_aZ+d_a\). Then
\[
\begin{aligned}
(a^2-1)(b-a)^2f_a\left(\frac{h_b-h_a}{b-a}\right)=(a^2-1)\bigl((h_b-h_a)^2+c_a(b-a)(h_b-h_a)+d_a(b-a)^2\bigr).
\end{aligned}
\]
Replacing \(b\) and \(h_b\) in the last expression by \(X\) and \(Y\), respectively, we define
\[
Q_a(X,Y)=(a^2-1)\bigl((Y-h_a)^2+c_a(X-a)(Y-h_a)+d_a(X-a)^2\bigr).
\]
It follows that, for distinct \(a,b\in\mathcal R\), \(Q_a(b,h_b)=-Q_b(a,h_a)\). Since \(Q_a(a,h_a)=0\), this equality also holds when \(a=b\). Thus
\[
Q_a(b,h_b)=-Q_b(a,h_a)\qquad\text{for all }a,b\in\mathcal R.
\]

To apply Lemma~\ref{lem:matrix-representation}, we need to eliminate the \(Y^2\) term while preserving the preceding identity. The coefficient of \(Y^2\) in \(Q_a(X,Y)\) is \(a^2-1\). If we subtract only \((a^2-1)Y^2\) from \(Q_a(X,Y)\), the identity \(Q_a(b,h_b)+Q_b(a,h_a)=0\) gives
\[
\bigl(Q_a(b,h_b)-(a^2-1)h_b^2\bigr)+\bigl(Q_b(a,h_a)-(b^2-1)h_a^2\bigr)=-(a^2-1)h_b^2-(b^2-1)h_a^2.
\]
Adding \((X^2-1)h_a^2\) to \(Q_a(X,Y)-(a^2-1)Y^2\) contributes \((b^2-1)h_a^2\) at \((b,h_b)\). Interchanging \(a\) and \(b\) gives the contribution \((a^2-1)h_b^2\) at \((a,h_a)\). These two contributions cancel the right-hand side. We therefore define
\begin{equation}\label{eq:Gdef}
G_a(X,Y)=Q_a(X,Y)-(a^2-1)Y^2+(X^2-1)h_a^2.
\end{equation}
Substituting the expression for \(Q_a(X,Y)\) into~\eqref{eq:Gdef} and collecting the terms in \(Y-h_a\), we obtain
\begin{equation}\label{eq:Gexpanded}
G_a(X,Y)=(a^2-1)\bigl(c_a(X-a)-2h_a\bigr)(Y-h_a)+(a^2-1)d_a(X-a)^2+(X^2-a^2)h_a^2.
\end{equation}
For any \(a,b\in\mathcal R\), we have
\begin{equation}\label{eq:skewG}
\begin{aligned}
G_a(b,h_b)
&=Q_a(b,h_b)-(a^2-1)h_b^2+(b^2-1)h_a^2\\
&=-Q_b(a,h_a)-(a^2-1)h_b^2+(b^2-1)h_a^2\\
&=-G_b(a,h_a).
\end{aligned}
\end{equation}
Substituting \(X=a\) into~\eqref{eq:Gdef} gives
\begin{align}
G_a(a,Y)
&=(a^2-1)(Y-h_a)^2-(a^2-1)Y^2+(a^2-1)h_a^2\notag\\
&=(a^2-1)\bigl(-2h_aY+2h_a^2\bigr)\notag\\
&=-2(a^2-1)h_a(Y-h_a).
\label{eq:diag}
\end{align}
Thus the coefficient of \(Y\) in \(G_a(a,Y)\) is \(-2(a^2-1)h_a\). Since \(q\) is odd, multiplying this coefficient by \(-1/2\) gives the required value \((a^2-1)h_a\). Thus it remains to express this coefficient as a polynomial in \(a\) of degree at most three.

To do so, we use the matrix representation of \(G_a(X,Y)\). By~\eqref{eq:Gexpanded}, the polynomial \(G_a(X,Y)\) has total degree at most two and contains no \(Y^2\) term. Hence it is a linear combination of the five monomials
\[
1,\quad X,\quad X^2,\quad Y,\quad XY.
\]
Since the vectors in Case~2 span \(\F_{q^2}^{\,5}\), we can choose five of them as a basis and use~\eqref{eq:skewG} to represent all the polynomials \(G_a(X,Y)\) by a single matrix. This representation allows us to determine the coefficient of \(Y\) in \(G_a(a,Y)\) as a polynomial in \(a\).

By Lemma~\ref{lem:matrix-representation}, this matrix \(M\) is skew-symmetric and satisfies~\eqref{eq:allM} for every \(a\in\mathcal R\).

It remains to determine the coefficient of \(Y\) in \(G_a(a,Y)\). Since
\[
(1,a,a^2,Y,aY)^{\mathsf T}=(1,a,a^2,0,0)^{\mathsf T}+Y(0,0,0,1,a)^{\mathsf T},
\]
substituting \(X=a\) into~\eqref{eq:allM} gives
\[
\begin{aligned}
G_a(a,Y)=(1,a,a^2,h_a,ah_a)M(1,a,a^2,0,0)^{\mathsf T}+Y(1,a,a^2,h_a,ah_a)M(0,0,0,1,a)^{\mathsf T}.
\end{aligned}
\]
Comparing the coefficients of \(Y\) in this equality and~\eqref{eq:diag}, we obtain
\[
-2(a^2-1)h_a=(1,a,a^2,h_a,ah_a)M(0,0,0,1,a)^{\mathsf T}.
\]

The right-hand side still involves \(h_a\). To eliminate it, observe that
\[
(1,a,a^2,h_a,ah_a)=(1,a,a^2,0,0)+h_a(0,0,0,1,a).
\]
Consequently,
\[
\begin{aligned}
-2(a^2-1)h_a=(1,a,a^2,0,0)M(0,0,0,1,a)^{\mathsf T}+h_a(0,0,0,1,a)M(0,0,0,1,a)^{\mathsf T}.
\end{aligned}
\]
Since \(M\) is skew-symmetric, for any column vector \(\mathbf y\in\F_{q^2}^{\,5}\), we have 
\[
\mathbf y^{\mathsf T}M\mathbf y
=(\mathbf y^{\mathsf T}M\mathbf y)^{\mathsf T}
=\mathbf y^{\mathsf T}M^{\mathsf T}\mathbf y
=-\mathbf y^{\mathsf T}M\mathbf y.
\]
As \(q\) is odd, it follows that \(\mathbf y^{\mathsf T}M\mathbf y=0\). In particular,
\[
(0,0,0,1,a)M(0,0,0,1,a)^{\mathsf T}=0.
\]
Hence
\[
-2(a^2-1)h_a=(1,a,a^2,0,0)M(0,0,0,1,a)^{\mathsf T}.
\]
We may therefore take
\[
\begin{aligned}
A(X)&=-\frac12 (1,X,X^2,0,0)
M(0,0,0,1,X)^{\mathsf T},\\
B(X)&=X^2-1.
\end{aligned}
\]
The entries of \((1,X,X^2,0,0)\) have degree at most two, and those of \((0,0,0,1,X)^{\mathsf T}\) have degree at most one. Since \(M\) is independent of \(X\), each term in the matrix product defining \(A(X)\) has degree at most \(2+1=3\). Hence \(\deg A\le3\). Clearly, \(\deg B=2\), \(B\ne0\), and \(B(-1)=0\). Moreover,
\[
A(a)=(a^2-1)h_a=B(a)h_a \qquad(a\in\mathcal R).
\]
This completes the proof.
\end{proof}

\subsection*{Completion of the proof of Theorem~\ref{th:main}}

\begin{proof}[\normalfont\bfseries Necessity]
Suppose that the set in~\eqref{eq:union} has exactly four elements. By Lemma~\ref{lem:counts}, \(s\notin\{0,1\}\) and~\eqref{eq:force} holds. By~\eqref{eq:g}, \(g\le(q+1)/2\). In the first case we choose the even representative among \(s\) and \(1-s\) modulo \(q+1\) and use the unique integer \(r\in\{0,\ldots,q\}\) satisfying \(r(1-s)\equiv s\pmod{q+1}\).

\textbf{Case 1. \(g<(q+1)/2\).} We prove that \(r=2\) or \(r=q-1\). For \(q=3\), the bounds \(2\le r\le q-1\) give \(r=2\). To prove the assertion for the remaining values of \(q\), suppose that \(q\ge5\). Let \(A,B\) be as in Lemma~\ref{lem:low}. For \(t\in\mathcal R\), the denominator \(t^r-1\) is nonzero. Substituting the definition of \(h_t\) into~\eqref{eq:AB} gives
\begin{align*}
A(t)=B(t)\frac{t-1}{t^r-1}\quad\Longrightarrow\quad (t^r-1)A(t)=(t-1)B(t)\quad\Longrightarrow\quad t^rA(t)=A(t)+(t-1)B(t).
\end{align*}
This leads us to define
\[
J(X)=A(X)+(X-1)B(X).
\]
Since \(\deg A\le3\) and \(\deg B\le2\), we have \(\deg J\le3\). Moreover, \(J-A=(X-1)B\ne0\), which implies that \(A\) and \(J\) cannot both be the zero polynomial. The preceding calculation gives \(t^rA(t)=J(t)\) for every \(t\in\mathcal R\). At \(1\) and \(-1\) the quotient defining \(h_t\) is undefined, and we verify the equality separately. At \(1\) we have \(J(1)=A(1)=1^rA(1)\). At \(-1\), the condition \(B(-1)=0\) and the evenness of \(r\) give \(J(-1)=(-1)^rA(-1)\). Thus
\begin{equation}\label{eq:AJ}
t^rA(t)=J(t)\qquad(t\in\mathcal R\cup\{1,-1\}).
\end{equation}
These are \(|\mathcal R|+2=q-g+2\) distinct elements, since neither \(1\) nor \(-1\) belongs to \(\mathcal R\).

For every \(t\in\mathcal R\cup\{1,-1\}\), we have \(t^{q+1}=1\). Multiplying~\eqref{eq:AJ} by \(t^{q+1-r}\) therefore gives \(A(t)=t^{q+1-r}J(t)\). Hence both polynomials
\[
X^rA(X)-J(X)\qquad\text{and}\qquad A(X)-X^{q+1-r}J(X)
\]
are zero at all \(|\mathcal R|+2\) points of \(\mathcal R\cup\{1,-1\}\).

Since \(\gcd(r,q+1)=2\) by~\eqref{eq:gcd} and \((q+1)/2>2\), we have \(r\ne(q+1)/2\). Thus the smaller of \(r\) and \(q+1-r\) is at most \((q+1)/2-1\). Since \(\deg A\le3\) and \(\deg J\le3\), the polynomial corresponding to the smaller exponent has degree at most
\[
3+\min\{r,q+1-r\}\ \le\ \frac{q+1}{2}+2\ <\ |\mathcal R|+2,
\]
where the last inequality follows from~\eqref{eq:size}. This polynomial must therefore be identically zero. Hence \(J(X)=X^rA(X)\) if \(r<q+1-r\), and \(A(X)=X^{q+1-r}J(X)\) otherwise. Since \(A\) and \(J\) cannot both be zero, either identity implies that both are nonzero. If \(r<q+1-r\), then \(\deg J=r+\deg A\), so \(\deg J-\deg A=r\). If \(r>q+1-r\), then \(\deg A=q+1-r+\deg J\), so \(\deg A-\deg J=q+1-r\). In either case, the absolute difference between the two degrees equals the smaller of \(r\) and \(q+1-r\). Since both degrees lie between \(0\) and \(3\), we obtain
\[
\min\{r,q+1-r\}=|\deg A-\deg J|\le3.
\]
Since \(r\) and \(q+1-r\) are both positive even integers, their minimum must be \(2\). Thus \(r=2\) or \(r=q-1\).

To recover \(d\) for all \(q\ge3\) in Case~1, rewrite \(r(1-s)\equiv s\pmod{q+1}\) as \((r+1)s\equiv r\pmod{q+1}\). If \(r=q-1\equiv-2\pmod{q+1}\), then \(-s\equiv-2\pmod{q+1}\), so \(s\equiv2\pmod{q+1}\). This gives \(d\equiv2q-1\pmod{q^2-1}\). If \(r=2\), then \(3s\equiv2\pmod{q+1}\) and \(3\nmid(q+1)\) by~\eqref{eq:gcd}. Now
\begin{align*}
(2q-1)d-1&=(q-1)\bigl(2+(2q-1)s\bigr),\\ 2+(2q-1)s&\equiv2-3s\pmod{q+1}.
\end{align*}
Hence \(q^2-1=(q-1)(q+1)\) divides \((2q-1)d-1\) precisely when \(q+1\) divides \(2-3s\). Thus \(d\) is the inverse of \(2q-1\) modulo \(q^2-1\). Such an inverse exists precisely when \(3\nmid(q+1)\), since~\eqref{eq:g} at \(s=2\) gives \(\gcd(2q-1,q^2-1)=\gcd(3,q+1)\).

\textbf{Case 2. \(g=(q+1)/2\).} We are still assuming that the set in~\eqref{eq:union} has exactly four elements. To see why \(g\) can exceed \(3\), observe that \(z=-1\) satisfies~\eqref{eq:roots} when \((u,v)=(1,0)\), so \eqref{eq:zero} gives \(k(1,0)=g\). This is consistent with the bound \(k(u,v)\le3\) in~\eqref{eq:force}, since only pairs with \(u,v\in\F_{q^2}^*\) occur in~\eqref{eq:range}. We can now determine the possible values of \(s\) directly from~\eqref{eq:g}. The integer \(g=\gcd(2s-1,q+1)\) is odd because it divides the odd integer \(2s-1\). Since \(q+1=2g\) in this case, \(q+1\) is divisible by \(2\) but not by \(4\). Thus \(q+1\equiv2\pmod4\), and hence \(q\equiv1\pmod4\). By~\eqref{eq:g}, \(2s-1\) is a multiple of \((q+1)/2\). The multiplier is odd because \(2s-1\) is odd. Reducing modulo \(q+1\) gives
\[
2s-1\equiv\frac{q+1}{2}\pmod{q+1} \quad\Longleftrightarrow\quad s\equiv\frac{q+3}{4}\pmod{(q+1)/2}.
\]
In the equivalence we divided the congruence for \(2s\) by two, halving the modulus as well. The two residues of \(s\) modulo \(q+1\) are \((q+3)/4\) and \((3q+5)/4\). Their sum is \(q+2\), so \(s\mapsto1-s\) interchanges them. Taking \(s=(q+3)/4\) gives \(d=1+\frac{q+3}{4}(q-1)=\left(\frac{q+1}{2}\right)^2\).

By~\eqref{eq:conj}, in both cases the replacement of \(s\) by \(1-s\) corresponds to multiplication of \(d\) by \(q\) modulo \(q^2-1\). Thus, if the set in~\eqref{eq:union} has exactly four elements, then, up to multiplication by \(q\) modulo \(q^2-1\), \(d\) must be one of
\[
2q-1,\qquad(2q-1)^{-1}\quad\bigl(3\nmid(q+1)\bigr),\qquad\left(\frac{q+1}{2}\right)^2\quad(q\equiv1\pmod4).
\]
This proves necessity.

\noindent\textbf{Sufficiency.}
We now show that each of the above decimations gives exactly the four cross correlation values stated in Theorem~\ref{th:main} for every fixed \(\ell\) with \(0\le\ell<g\). For \(d=2q-1\) (see~\cite{Hel} for \(g=1\) and~\cite{XHC} for \(g=3\)), multiplying~\eqref{eq:roots} by \(z\) gives the cubic \(uz^3-\bar v z^2-vz+\bar u=0\). Since \(u\ne0\), this polynomial has degree three. Thus \(k(u,v)\le3\) for all \(u,v\in\F_{q^2}^*\).

For \(d=((q+1)/2)^2\) with \(q\equiv1\pmod4\), we have \(s=(q+3)/4\). Luo~\cite[Lemma~2.1]{Luo} showed that \(C_\ell(\tau)\in\{-1-q,-1,-1+q,-1+2q\}\) for every \(\ell\) and \(\tau\) in~\eqref{eq:corr}. By~\eqref{eq:range}, this implies \(k(u,v)\le3\) for every pair of nonzero coefficients.

In both cases, \(2\le s\le q\), so Lemma~\ref{lem:fixed-offset} and~\eqref{eq:red} give all four stated values for each fixed \(\ell\). By Section~\ref{sec:prelim}, multiplication by \(q\) modulo \(q^2-1\) only permutes the individual distributions. When \(3\nmid(q+1)\), inversion preserves the set of values for \(d=2q-1\), and \(\ell=0\) is the only possibility since \(g=1\).
\end{proof}

Theorem~\ref{th:main} also characterizes the Niho-type decimations \(d\) for which \(\max_{\ell,\tau}|C_\ell(\tau)|=2q-1\).

\begin{corollary}\label{cor:peak}
Let \(q=p^m\), where \(p\) is an odd prime and \(m\ge1\). Let \(d=1+s(q-1)\) with \(2\le s\le q\), and put \(g=\gcd(d,q^2-1)\). For every fixed \(\ell\) with \(0\le\ell<g\), \(\max_{0\le\tau<q^2-1}|C_\ell(\tau)|\ge 2q-1\). Moreover, \(\max_{\ell,\tau}|C_\ell(\tau)|=2q-1\) if and only if, up to multiplication by \(q\) modulo \(q^2-1\), \(d\) is one of the decimations listed in Theorem~\ref{th:main}. For all other \(d\) in the stated range, \(\max_{\ell,\tau}|C_\ell(\tau)|\ge 3q-1\).
\end{corollary}
\begin{proof}
Fix \(0\le\ell<g\) and put \(u=\psi^\ell\). By~\eqref{eq:red}, it suffices for the first assertion to find \(v\in\F_{q^2}^*\) such that~\eqref{eq:roots} has at least three distinct roots in \(U\).

If \(\gcd(s,q+1)\ge3\), take \(v=u\). Every solution of \(z^s=1\) in \(U\) is then a root of~\eqref{eq:roots}. Similarly, if \(\gcd(1-s,q+1)\ge3\), take \(v=\bar u\). Every solution of \(z^{1-s}=1\) in \(U\) is then a root.

Otherwise, since \(q+1\) is even and exactly one of \(s\) and \(1-s\) is even, the two greatest common divisors are \(1\) and \(2\) in some order. We can now use the constructions in the proof of Lemma~\ref{lem:fixed-offset}, which do not require~\eqref{eq:force} to produce three distinct roots. 

If \(\ell=0\), then \(u=1\). Choose \(z_0\in U\setminus\{1,-1\}\) such that \(z_0^{2s-1}\ne-1\). Such a choice is possible because \(z^{2s-1}=-1\) has exactly \(g\) roots in \(U\), including \(-1\) and excluding \(1\), leaving \(q-g>0\) choices for \(z_0\). Put \(v=\frac{z_0^s+z_0^{1-s}}{1+z_0}\). Then \(v\ne0\), and \(\bar z_0=z_0^{-1}\) gives \(\bar v=v\). Thus \(-1,z_0,z_0^{-1}\) are three distinct roots of~\eqref{eq:roots}.

If \(0<\ell<g\), then \(\bar u/u=\alpha^\ell\ne\pm1\), since \(g\le(q+1)/2\). For even \(s\), take \(v=u\). By~\eqref{eq:factor}, the roots satisfy \(z^s=1\) or \(z^{1-s}=u/\bar u\). The first equation has the two roots \(1,-1\), and the second has a unique root different from both. For odd \(s\), take \(v=\bar u\). The two equations are now \(z^{1-s}=1\) and \(z^s=\bar u/u\), which again give three distinct roots. This proves the first assertion.

For every \(d\) listed in Theorem~\ref{th:main}, the four values are \(-1-q,-1,-1+q,-1+2q\) for each fixed \(\ell\). Their maximum magnitude is \(2q-1\), since \(q\ge3\). For any other \(d\) in the stated range, Theorem~\ref{th:main} and Lemma~\ref{lem:counts} imply that~\eqref{eq:force} fails. Thus \(k(u,v)\ge4\) for some \(u,v\in\F_{q^2}^*\). By~\eqref{eq:range}, some cross correlation value is at least \(q(4-1)-1=3q-1\).
\end{proof}

\section{Conclusion}\label{conclusion}
Let \(q\) be an odd prime power and let \(d=1+s(q-1)\) with \(2\le s\le q\). We proved that \(C_\ell(\tau)\) takes exactly four distinct values as \(\ell\) and \(\tau\) vary if and only if \(\max_{\ell,\tau}|C_\ell(\tau)|=2q-1\). Up to multiplication by \(q\) modulo \(q^2-1\), the only such Niho-type decimations are \(2q-1\), its multiplicative inverse modulo \(q^2-1\) when \(3\nmid(q+1)\), and \(((q+1)/2)^2\) when \(q\equiv1\pmod4\). In each case, all four values \(-1-q\), \(-1\), \(-1+q\) and \(-1+2q\) occur for every fixed \(\ell\).

We also proved that \(\max_{\ell,\tau}|C_\ell(\tau)|\ge3q-1\) whenever \(d\) does not belong to any of the three classes given in Theorem~\ref{th:main}. Using~\eqref{eq:range}, we checked all odd prime powers \(q<10^4\) and all \(2\le s\le q\). Our computations show that, for \(q<10^3\), \(\max_{\ell,\tau}|C_\ell(\tau)|=3q-1\) if and only if \((q,d)\in\{(5,13),(5,17),(27,287),(27,469)\}\). It would be interesting to determine all pairs \((q,d)\) that satisfy \(\max_{\ell,\tau}|C_\ell(\tau)|=3q-1\).

\end{document}